\documentclass[lettersize,journal]{IEEEtran}
\usepackage{amsmath,amsfonts}
\usepackage{algorithm}  
\usepackage{algorithmicx}  
\usepackage{algpseudocode} 
\usepackage{array}
\usepackage[caption=false,font=normalsize,labelfont=sf,textfont=sf]{subfig}
\usepackage{textcomp}
\usepackage{stfloats}
\usepackage{booktabs}
\usepackage{url}
\usepackage{verbatim}
\usepackage{graphicx}
\usepackage{bigstrut}
\usepackage{cite}
\usepackage{cuted} 
\usepackage{dsfont}
\usepackage{enumitem}
\usepackage{subfig}
\usepackage{array}
\usepackage{tabularx}
\begin{document}

\title{ChannelFM-GT: A Generative Transformer-Based Channel Foundation Model for Full-Dimensional Channel Prediction from Digital Twin Environments}

\author{Zhen~Zhang,~Jianhua~Zhang,~Silu~Xing,~Yuxiang~Zhang,~Li~Yu,~Yichen~Cai,~Nan~Cheng,~Guangjin~Pan,~Yaru~Fu
\thanks{This work was supported by the National Natural Science Foundation of China under Grant 62525101. (\emph{Corresponding author: Jianhua Zhang.})}
\thanks{Zhen~Zhang and Silu~Xing are with the Inner Mongolia Key Laboratory of Intelligent Communication and Sensing and Signal Processing, Inner Mongolia University, Hohhot 010021, China (e-mail: zhenzhang@imu.edu.cn; siluxing@mail.imu.edu.cn).}
\thanks{Jianhua~Zhang, Yuxiang~Zhang, Li~Yu and Yichen~Cai are with the State Key Laboratory of Networking and Switching Technology, Beijing University of Posts and Telecommunications, Beijing 100876, China (e-mail: \{jhzhang, zhangyx, li.yu, caiyichen\}@bupt.edu.cn).}
\thanks{Nan~Cheng is with the School of Telecommunications Engineering, Xidian University, Xi’an 710071, China (e-mail: dr.nan.cheng@ieee.org).}
\thanks{Guangjin~Pan is with the Department of Electrical Engineering, Chalmers University of Technology, 41296 Gothenburg, Sweden (e-mail: guangjin.pan@chalmers.se).}
\thanks{Yaru~Fu is with the School of Science and Technology, Hong Kong Metropolitan University, Hong Kong, China (e-mail: yfu@hkmu.edu.hk).}

}



\maketitle

\begin{abstract}
Open and intelligent 6G radio access networks (RANs) require channel intelligence that is independent of vendor-specific implementations and reusable across heterogeneous network functions. However, existing channel predictions lack a unified learning foundation for capturing the mapping from physical environments to wireless channels, making them difficult to transfer and reuse in open and disaggregated RAN architectures. In this paper, we propose ChannelFM-GT, a digital twin (DT)-enabled channel foundation model with generative Transformers that establishes an end-to-end environment-to-channel learning capability. Coordinate radiation maps and material-aware point clouds are constructed to encode transmitter (Tx)/receiver (Rx) locations, scene geometry, and electromagnetic material properties. Based on this unified DT representation, a generative Transformer predicts structured multipath characteristics at the Tx and Rx sides using power, delay, and mask matrices, accommodating the variable number and unordered nature of multipath components. A statistically calibrated Hungarian matching scheme aligns the two predicted path sets and reconstructs the wideband channel. For Open RAN integration, ChannelFM-GT separates model management and training/update orchestration from near-real-time inference, in which a proposed service exposes reusable, environment-aware, structured channel knowledge to downstream applications. Simulation results show that ChannelFM-GT achieves accurate multipath prediction, reliable channel reconstruction, and robust generalization to previously unseen scenes. 

\end{abstract}   


\section{Introduction}
Open and intelligent sixth-generation (6G) radio access networks (RANs) are expected to be cloud-native, virtualized, and disaggregated, with standardized interfaces allowing network functions from different vendors to be deployed and optimized independently \cite{ORAN_survey, ORAN_AI}. The RAN intelligent controller (RIC) supports data-driven optimization through rApps hosted by the service management and orchestration (SMO)/non-real-time (Non-RT) RIC and xApps hosted by the Near-RT RIC, with the latter enabling near-real-time control loops for scheduling, mobility management, beam management, and other radio-resource functions. These applications may be supplied by different vendors and updated independently, while requiring channel information for the same links. 

This disaggregated operation motivates a common channel representation across application boundaries, shared use of data and prediction results, and model management decoupled from application-specific control \cite{ACM, Multi-LLM}. Maintaining a separate predictor within each xApp may duplicate environmental processing and model updates, while producing inconsistent channel descriptions. Therefore, a shared channel-knowledge service is desirable in an open RAN (O-RAN) to expose physically interpretable multipath characteristics and reconstructed channels through a common service interface. Separating model management and training/update orchestration from Near-RT inference allows the prediction capability to evolve independently of the downstream control applications.

\IEEEpubidadjcol
Accurate and efficient channel prediction is fundamental to such channel intelligence, particularly as higher carrier frequencies, wider bandwidths, and larger antenna arrays make wireless channels increasingly high-dimensional, sparse, and location-dependent \cite{haiyang}. Traditional channel models are generally categorized as deterministic or statistical approaches \cite{zhaoxw}. Deterministic methods, such as ray tracing and map-based modeling, provide accurate and interpretable site-specific channels at high computational cost, whereas statistical models offer efficient channel generation but cannot adequately capture instantaneous propagation changes in specific environments \cite{mmwave_rt,map_model,3gpp}. 

Artificial intelligence (AI)-based channel prediction has therefore been introduced to learn nonlinear mappings from available observations to channel responses or propagation parameters with substantially reduced online computation \cite{GAN_CM1}. Existing AI-based methods have been developed for channel impulse response prediction \cite{AI_CM5}, shadowing estimation \cite{AI_CM4}, angular and delay statistics prediction \cite{AI_CM1, AI_CM3}, and multipath generation \cite{AI_CM2}. However, these models are typically trained for a single-communication scenario or a single-channel characteristic. Changing the target task or deployment condition often requires a separately designed model or extensive retraining, making the resulting channel intelligence difficult to transfer and reuse across heterogeneous network functions in O-RAN architectures.

\begin{table*}[!t]
    \centering
    \caption{Comparison of ChannelFM-GT with related wireless foundation models.}
    \label{tab_FMC}
    \footnotesize
    \renewcommand{\arraystretch}{1.25}
    \setlength{\tabcolsep}{5pt}

    \begin{tabularx}{\textwidth}{
        @{}
        >{\raggedright\arraybackslash}p{0.14\textwidth}
        >{\raggedright\arraybackslash}X
        >{\raggedright\arraybackslash}p{0.15\textwidth}
        >{\raggedright\arraybackslash}p{0.18\textwidth}
        >{\raggedright\arraybackslash}p{0.24\textwidth}
        @{}
    }
        \toprule
        \textbf{Model}
        & \textbf{Input Modalities}
        & \textbf{Predicted Quantities}
        & \textbf{Variable-Path Representation}
        & \textbf{Channel Reconstruction}
        \\
        \midrule

        ChannelGPT~\cite{ChannelGPT}
        & CSI, Multi-View RGB Images, and Locations, Depending on the Task
        & CSI and Path Loss
        & No Explicit Path Output
        & Direct CSI Recovery
        \\

        \addlinespace[5pt]

        MUSE-FM~\cite{MUSEFM}
        & Scene Graph, Task Instructions, and Task-Specific Wireless Data
        & CSI or Other PHY-Task Outputs
        & No Explicit Path Output
        & Direct CSI Estimation
        \\

        \addlinespace[5pt]

        WiCo-MG~\cite{WICOMG}
        & RGB Images, Frequency, and Path-Index Conditioning
        & Multipath Power, Delay, and Angles
        & Path-Index-Conditioned Top-$N$ Paths
        & Power Delay Profiles/Power Angular Spectrum
        \\

        \addlinespace[5pt]

        ChannelFM-GT
        & Material-Aware 3D Point Clouds and Transceiver Locations
        & Multipath Power, Delay, and Angles
        & Mask-Based Variable-Cardinality Path Sets
        & Wideband MIMO Channel Reconstruction
        \\

        \bottomrule
    \end{tabularx}
\end{table*}

Foundation models provide a potential solution by learning reusable representations from broad data and adapting them to multiple tasks or configurations \cite{foundation_model,xiangcheng}. In the wireless communication domain, \cite{CFM_survey} systematically introduced the concept, methodologies, and research opportunities of channel foundation models (CFMs). ChannelGPT develops a channel foundation model that integrates wireless channel and multimodal environment data for long-range channel state information (CSI) prediction \cite{ChannelGPT}. MUSE-FM uses scene information as prior knowledge for multiple physical-layer tasks, while WiCo-MG learns sensing-to-multipath generation from RGB images in unmanned aerial vehicle (UAV)-to-ground scenarios \cite{MUSEFM, WICOMG}. Table \ref{tab_FMC} compares these models with the proposed ChannelFM-GT across input modalities, predicted quantities, variable-path representation, and channel reconstruction. Since multipath characteristics are jointly determined by scene geometry and material properties \cite{engineering}, ChannelFM-GT uses material-aware 3D environment representations to predict the multipath components, which may vary in number, for wideband channel reconstruction.

Digital twin (DT) technology provides a physically grounded basis for this environment-to-channel mapping \cite{ZDT1,ZDT3}. A wireless DT maintains a virtual representation of the physical propagation environment by integrating geometry, material properties, transmitter (Tx)/ receiver (Rx) states, and sensing data, thereby enabling environment-aware network analysis and prediction \cite{ZDT2,DT1}. Existing studies have investigated DT-aided CSI feedback \cite{DT_CSI}, path loss prediction \cite{DT_path}, beam prediction \cite{DT_beam}, and UAV network virtualization~\cite{ESCM}. Compared with a foundation model that relies only on partial CSI, a DT-enabled foundation model can infer how changes in transceiver positions and surrounding scatterers affect the channel, making the learned intelligence more physically interpretable and potentially reusable across downstream RAN functions. From an O-RAN perspective, DT can provide shared environmental context, while the resulting structured channel representation can be exposed to different xApps through a proposed reusable channel knowledge service.

Nevertheless, establishing this DT environment-to-channel mapping is challenging. A complete small-scale geometric channel contains a variable number of propagation paths, and each path is jointly characterized by power, delay, azimuth and elevation angles of departure (AoD), and azimuth and elevation angles of arrival (AoA). The resulting multipath set is variable-dimensional and unordered, which is incompatible with conventional fixed-output regression. Moreover, predicting Tx- and Rx-side parameters independently produces two unordered path sets with possibly different cardinalities. Without explicit path-wise correspondence, these results cannot be used to reconstruct a physically consistent multiple-input multiple-output (MIMO) channel. Therefore, a direct and structured foundation model is desirable for learning the global mapping from DT environments to multipath distributions while supporting complete channel reconstruction.

To address these challenges, we propose ChannelFM-GT, a DT-enabled channel foundation model with generative Transformers for intelligent channel prediction. As an initial realization of this framework, this work focuses on establishing the fundamental DT environment-to-channel learning capability: a unified DT representation is mapped to structured multipath characteristics and then to the complete wideband channel. For O-RAN integration, ChannelFM-GT separates DT and model management and training/update orchestration in the SMO/Non-RT RIC from inference in the Near-RT RIC, enabling heterogeneous downstream xApps to consume reusable environment-aware structured channel knowledge. Hence, the main contributions are summarized as follows:

$\bullet$ \emph{Physically grounded DT representation for reusable channel intelligence:} We establish an end-to-end learning foundation from physical environments to structured wireless channels. Using computer vision, coordinate radiation maps and material-aware point clouds jointly encode link locations, 3D scatterer geometry, and electromagnetic material properties. This physically grounded representation provides a common basis for reusable channel intelligence rather than requiring a separate channel prediction model for each vendor or xApp.

$\bullet$ \emph{Generative Transformer-based structured multipath prediction:} We develop a DT-oriented channel representation that converts the variable-cardinality and unordered multipath set into power, delay, and mask matrices, which characterize the discrete power-angle spectrum (PAS) and delay-angle spectrum (DAS) of the multipath distribution. A cross-modal generative Transformer with adversarial training predicts these structured matrices independently at the Tx and Rx sides, thereby learning the global relationship between DT environments and multipath propagation characteristics.

$\bullet$ \emph{Statistically calibrated path alignment and channel reconstruction:} We formulate the Tx–Rx path pairing as a correspondence-free matching problem. A Hungarian matching-based method is developed to match the parameters of the same path at both ends. Uncertainty scales and quantile-based gates are calibrated from the training results, and candidate path pairs are filtered via physical gating and evaluated using a robust cost function to obtain path-wise correspondence. Finally, the aligned multipath parameters enable complete wideband channel reconstruction.

The rest of the paper is organized as follows: Section \uppercase\expandafter{\romannumeral2} presents the proposed ChannelFM-GT architecture. Section \uppercase\expandafter{\romannumeral3} describes the dataset construction and method parameters. The simulation results are presented in Section \uppercase\expandafter{\romannumeral4}, and Section \uppercase\expandafter{\romannumeral5} concludes the paper. \emph{Notations:} Fonts $x$, $\boldsymbol{\rm x}$, and $\boldsymbol{\rm X}$ represent scalars, vectors, and matrices, respectively. Denote $\boldsymbol{\rm [x]}_m$, $\boldsymbol{\rm [X]}_{m,n}$, $\boldsymbol{\rm [X]}_{m,:}$ and $\boldsymbol{\rm [X]}_{:,n}$ as the $m$-th entry of the vector $\boldsymbol{\rm x}$, entry at the $m$-th row and $n$-th column of matrix $\boldsymbol{\rm X}$, $m$-th row of matrix $\boldsymbol{\rm X}$ and $n$-th column of matrix $\boldsymbol{\rm X}$, respectively. 

\section{The ChannelFM-GT Architecture}
In this section, we present both the O-RAN integration architecture and the technical realization of ChannelFM-GT. Firstly, we describe how DT construction, model management, and near-real-time inference are organized across the SMO/Non-RT RIC and the Near-RT RIC. Then, we introduce the core components of ChannelFM-GT: a DT-based environment and channel representation, generative Transformer networks, and a statistically calibrated path-alignment method that enable comprehensive wideband channel reconstruction.

\subsection{O-RAN Integration Architecture}
\begin{figure}[t]
\centering
\includegraphics[width=0.35\textwidth]{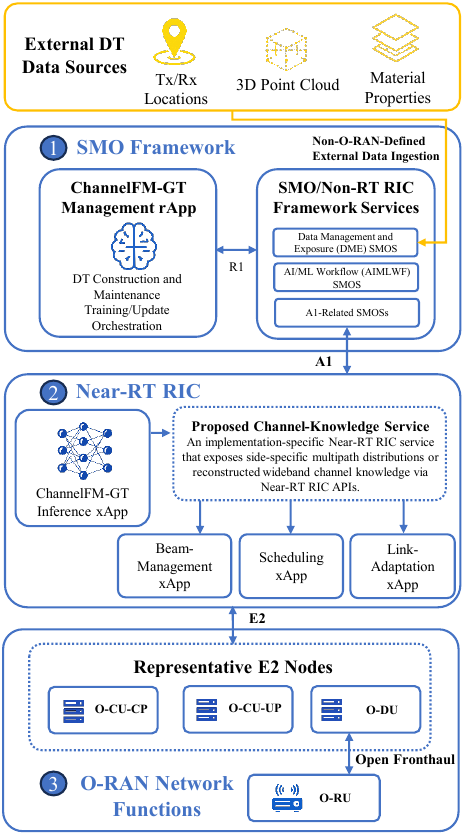}
\caption{The proposed O-RAN integration architecture for ChannelFM-GT.}
\label{fig_oran}
\end{figure}
In Fig. \ref{fig_oran}, we show the proposed logical integration of ChannelFM-GT into O-RAN. External DT data, including Tx/Rx locations, 3D point clouds, and electromagnetic material properties, are ingested by the data management and exposure (DME) SMO service (SMOS) through a non-O-RAN-defined interface. Within the SMO, a ChannelFM-GT management rApp uses R1 services, including DME, AI/ML Workflow (AIMLWF), and A1-related SMOSs, to coordinate DT construction and maintenance, model training and updating, and lifecycle management. The A1 interface supports policy, enrichment information, and ML model management interactions between the SMO/Non-RT RIC and the Near-RT RIC. At the Near-RT RIC, ChannelFM-GT is deployed as an inference xApp and exposes reusable environment-aware structured channel knowledge through a proposed implementation-specific service. Depending on the downstream task, the proposed channel-knowledge service can directly expose the Tx-side or Rx-side multipath distribution, or invoke the optional path-alignment and channel-reconstruction module to provide a reconstructed wideband channel. Beam-management, scheduling, and link-adaptation xApps can consume such channel knowledge and perform application-specific control through E2 toward the corresponding E2 nodes. 

This allocation of responsibilities addresses the above requirements at three levels. The management rApp coordinates the shared DT representation and model lifecycle in the SMO/Non-RT RIC, avoiding the need for each consuming xApp to independently maintain the DT representation and manage ChannelFM-GT updates. The inference xApp provides a common source of channel predictions for multiple consumers, with training and update orchestration kept outside the online inference path. Downstream xApps consume the exposed multipath characteristics or reconstructed channels while retaining their own E2 control logic. This service architecture reduces their dependence on ChannelFM-GT’s internal architecture and training procedure.

Geometry and material information can be cached as point clouds in a common scene coordinate frame. At the same time, more frequent Tx/Rx location updates require refreshing the coordinate radiation map and location-dependent coordinate transformations. The management rApp can publish environment snapshots with scene and version identifiers, along with validity timestamps. The inference service associates each Tx/Rx location update with a measurement timestamp with the applicable scene version and uses the same snapshot for both prediction branches. Geometry or material changes trigger a new snapshot, and the returned channel knowledge can retain the environment version and location timestamp.

\subsection{Digital Twin-Based Environment Representation}
\begin{figure*}[t]
\centering
\includegraphics[width=0.95\textwidth]{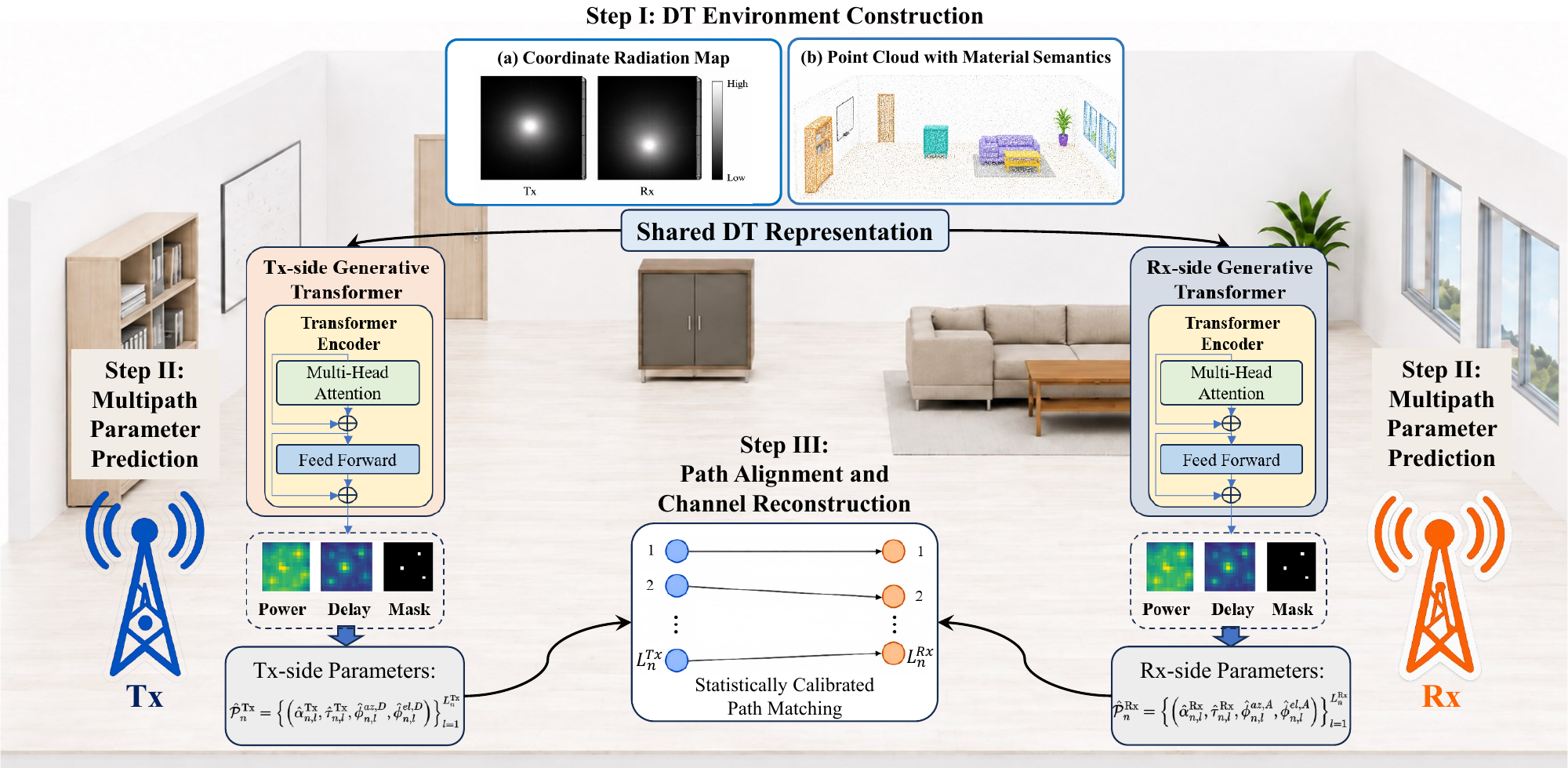}
\caption{The framework of the proposed ChannelFM-GT method.}
\label{fig_framework}
\end{figure*}
Efficient environmental representation is fundamental to ChannelFM-GT's environment-to-channel learning capability. In Fig. \ref{fig_framework}, the environmental representation is divided into two parts: a coordinate radiation map and a 3D point cloud with material semantics. Specifically, the coordinate radiation map encodes the locations of the Tx and Rx, while the 3D point cloud with material semantics encodes the scatterers' locations, sizes, and materials.

\subsubsection{Construction of the Coordinate Radiation Map}
To characterize the real-time locations of Tx and Rx, we construct a two-channel coordinate radiation map $\mathbf{G}_{\mathrm{2}}=[\mathbf{G}_{\mathrm{TX}};\mathbf{G}_{\mathrm{RX}}] \in \mathbb{R}^{2\times L_c\times L_r}$, where each channel $\mathbf{G}_{\mathrm{TX}}/\mathbf{G}_{\mathrm{RX}}$ encodes the spatial location of the Tx and Rx, respectively. The considered communication scene is defined in a three-dimensional Cartesian coordinate system with non-negative coordinates. The origin is placed at a corner of the scene, which corresponds to the lower-left reference point of the associated coordinate radiation map. Let $\mathbf{p}=(x_p,y_p,z_p)$ represent the physical coordinates of Tx or Rx. The considered scene is given by ($L_x,L_y$) meters, and the corresponding grayscale map has a resolution of $L_c\times L_r$ pixels. The mapping from physical coordinates to grayscale map is defined as
\begin{equation}
\bar c = \left\lfloor x_p \cdot \frac{L_c}{L_x} \right\rfloor, \quad
\bar r = L_r - \left\lfloor y_p \cdot \frac{L_r}{L_y} \right\rfloor - 1,
\end{equation}
where $\bar c \in \{0,1,\dots,L_c-1\}$, $\bar r \in \{0,1,\dots,L_r-1\}$ denote the column and row indices in the grayscale map, respectively. The vertical axis is flipped to align the upward physical $y$-axis with the downward grayscale map row index.

For each Tx/Rx node, a circular region centered at ($\bar c,\bar r$) with a radius $R_n$ is generated to represent its spatial location. Specifically, for each channel $\mathbf{G}_X$ ($X\in\{\mathrm{TX},\mathrm{RX}\}$), the pixel intensity is defined as
\begin{equation}
\mathbf{G}_X(c,r) = z_p \cdot \mathbb{I}\left((c - \bar c)^2 + (r - \bar r)^2 \leq R_n^2 \right),
\end{equation}
where $z_p$ is the height of the corresponding Tx/Rx node, and $\mathbb{I}(\cdot)$ denotes the indicator function. This formulation implies that pixels within the circular region encode the height of the Tx or Rx, while all other pixels are set to zero. By constructing this dual-channel representation, both the planar location and vertical height of Tx and Rx are jointly captured in a structured tensor form, which is well-suited for subsequent learning-based channel prediction tasks.

\subsubsection{Construction of the 3D Point Cloud with Material Semantics}
After determining the locations of the Tx and Rx, we employ a 3D point cloud to digitally represent the scattering environment. In the considered communication scenarios, such point clouds can be obtained via light detection and ranging (LiDAR) scanning or reconstructed from multi-view RGB images using advanced computer vision techniques \cite{3dpoint_2,3dpoint_1}. We denote the geometric point cloud as
\begin{equation}
\label{pc_without_m}
\mathcal{PC}=\left\{\mathbf{p}_{i}=\left(x{i}, y_{i}, z_{i}\right) \mid i=1,2, \ldots, N_{pc}\right\},
\end{equation}
where $N_{pc}$ represents the total number of points. To incorporate electromagnetic characteristics of the environment, each point $\mathbf{p}_i$ is further augmented with material properties, including conductivity $\sigma_i$, permittivity $\epsilon_i$, and effective thickness $t_i$, which are determined according to the material type of the corresponding physical object. Each point is redefined as
\begin{equation}
\mathbf{\tilde p}_{i}=\left(x_{i}, y_{i}, z_{i}, \sigma_i, \epsilon_i, t_i\right),
\end{equation}
and the point cloud is updated as $\tilde{\mathcal{PC}}$.

These material attributes play a critical role in characterizing electromagnetic wave interactions with the environment, such as reflection, scattering, and penetration, particularly in high-frequency bands where propagation is highly sensitive to material properties. As a result, the constructed material-aware point cloud provides a physically meaningful representation that bridges geometric sensing and electromagnetic channel modeling, serving as a foundation for subsequent channel generation and prediction.

\noindent\subsection{Digital Twin-Oriented Channel Representation}
\begin{figure}[t]
\centering
\includegraphics[width=0.48\textwidth]{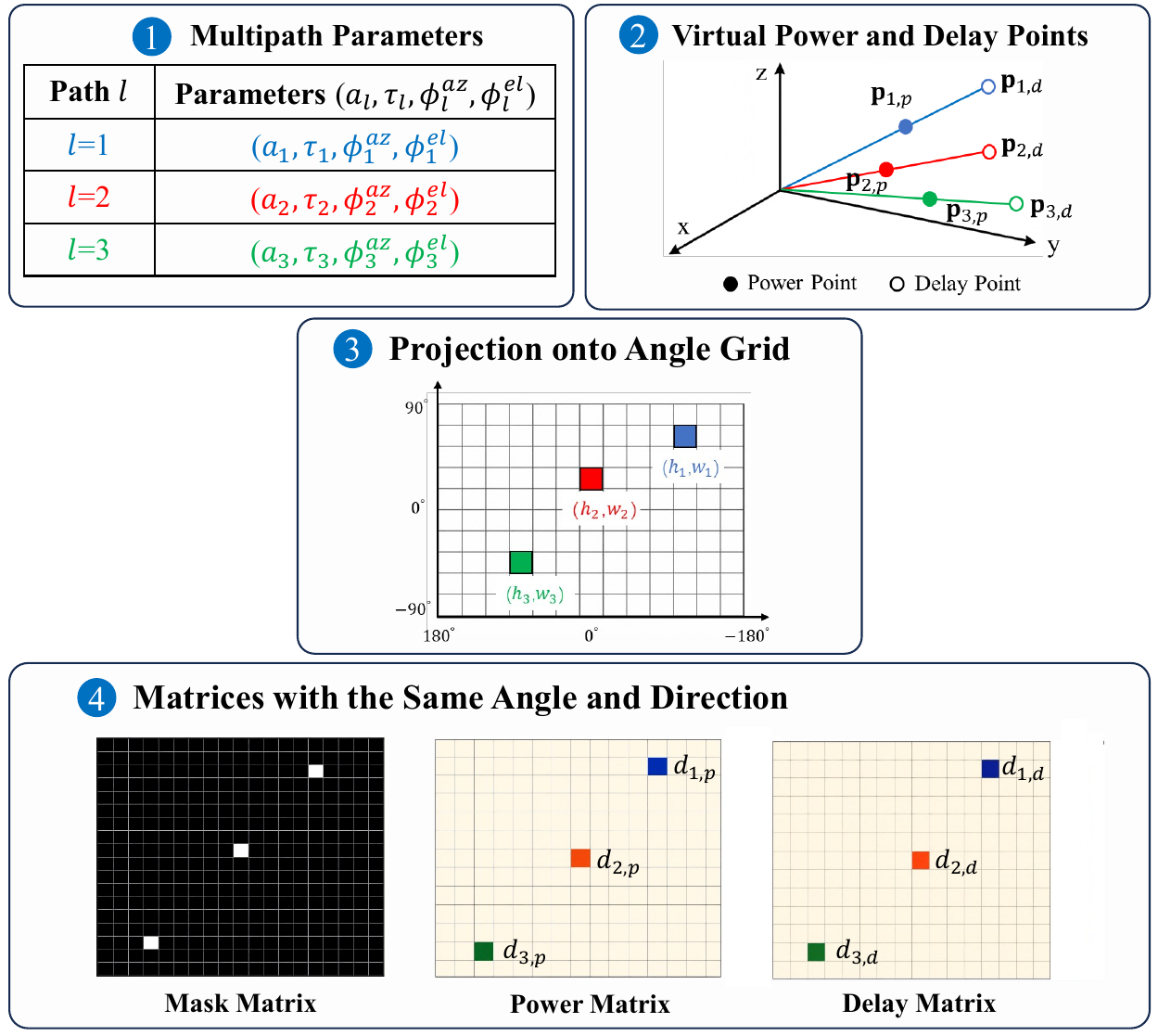}
\caption{The process of the proposed DT-oriented channel representation way.}
\label{fig_CE}
\end{figure}

Facing heterogeneous cross-modal data from DT environments to wireless channel multipath parameters, flexible and adaptive channel representation methods need to be developed. We split the $l$-th path parameters, such as power $\alpha_l$, delay $\tau_l$, azimuth AoD $\phi^{az,D}_{l}$, elevation AoD $\phi^{el,D}_{l}$, azimuth AoA $\phi^{az,A}_{l}$, and elevation AoA $\phi^{el,A}_{l}$, into Tx-side parameters ($\alpha_l$, $\tau_l$, $\phi^{az,D}_{l}$, $\phi^{el,D}_{l}$) and Rx-side parameters ($\alpha_l$, $\tau_l$, $\phi^{az,A}_{l}$, $\phi^{el,A}_{l}$). It should be noted that power and delay are present on both the Tx and Rx sides, which form the basis for subsequent path-parameter alignment. Next, we take the Tx-side parameter characterization as an example to introduce the DT-oriented channel representation approach as shown in Fig. \ref{fig_CE}.

To enable permutation-invariant geometric supervision, the $l$-th path is embedded as a pair of virtual power and delay points, whose directions encode the path angles and whose radial distances encode the normalized power and delay, respectively. Specifically, the power $\alpha_l$ and delay $\tau_l$ of the $l$-th path are first normalized as
\begin{equation}
\begin{aligned}
     d_{l,p} = K_p \left( \frac{\alpha_{l}}{\alpha_{\max}} \right)^{W_p} + E_p, \quad
     {d}_{l,d} = K_d \left( \frac{\tau_{l}}{\tau_{\max}} \right)^{W_d} + E_d,
    \label{CE}
\end{aligned}
\end{equation}
where $\alpha_{\max}$ and $\tau_{\max}$ are the maximum power and maximum delay, respectively. Both constants are computed once from the original dataset and kept fixed for all channel samples. Denote $K_p$ and $K_d$ as scaling factors, $W_p$ and $W_d$ as exponential factors, and $E_p$ and $E_d$ as biases. The subscripts $p$ and $d$ represent variables related to power and delay, respectively. Subsequently, the azimuth AoD $\phi^{az,D}_{l}$ and the elevation AoD $\phi^{el,D}_{l}$ are converted into a unit direction vector $\mathbf{u}_{l}=[\cos\phi^{az,D}_{l} \sin\phi^{el,D}_{l}, \sin\phi^{az,D}_{l} \sin\phi^{el,D}_{l}, \cos\phi^{el,D}_{l}]$. Hence, the coordinates of the virtual power point and virtual delay point corresponding to the $l$-th propagation path can be expressed by $\mathbf{p}_{l,p} = d_{l,p} \mathbf{u}_{l}$ and $\mathbf{p}_{l,d} = {d}_{l,d} \mathbf{u}_{l}$, respectively.

Then, all virtual power points are projected onto a normalized power matrix $\mathbf{D}_p$. Similarly, all virtual delay points are projected onto a normalized delay matrix $\mathbf{D}_d$. Meanwhile, the mask matrix $\mathbf{M}$ is constructed to mark the locations of effective points in the power matrix $\mathbf{D}_p$ and delay matrix $\mathbf{D}_d$. The dimensions of the three matrices are all $N_{H}$ rows and $N_{W}$ columns. Next, taking the projection of virtual power points onto a normalized power matrix as an example, the projection method for delay is the same. Specifically, for a full 360-degree azimuth angle range, we map the $l$-th virtual power point $\mathbf{p}_{l,p}=[ x_{l,p}, y_{l,p}, z_{l,p}]$ to the $h$-th row and $w$-th column of normalized power matrix:
\begin{equation} 
\begin{aligned}
&h= \mathcal{Q}_{N_H}\Bigg[N_H \biggl( 1- \frac{\arcsin (z_{l,p} d_{l,p}^{-1})+\mid \phi^{el,D}_{\text{down}} \mid}{\phi^{el,D}_{\text{fov}}} \biggl)\Bigg], \\
& w= \mathcal{Q}_{N_W}\Bigg[\frac{N_W}{2}\biggl(1-\frac{\operatorname{atan2} (y_{l,p}, x_{l,p})}{\pi} \biggl)\Bigg] ,
\label{project}
\end{aligned}
\end{equation} 
where $\phi^{el,D}_{\text{up}} = \pi/2 -\phi^{el,D}_{\text{min}}$ and $\phi^{el,D}_{\text{down}} = \pi/2 - \phi^{el,D}_{\text{max}}$ are the up and down vertical field of view (FoV) of the virtual power point relative to the Tx, respectively. Denote $\phi^{el,D}_{\text{min}}$ and $\phi^{el,D}_{\text{max}}$ as the minimum and maximum values of the elevation AoD, respectively. Meanwhile, $\phi^{el,D}_{\text{fov}} = \mid \phi^{el,D}_{\text{up}} \mid + \mid \phi^{el,D}_{\text{down}} \mid$ is the vertical FoV. Here, $\mathcal{Q}_{N}[t]=\min\{N-1,\max\{0,\text{round}(t)\}\}$ rounds the continuous projection coordinate to the nearest integer and clips it to the valid index range. Half-integer ties are rounded to the nearest even integer. Zero-based indexing is used, with $h \in \{0,...,N_H-1\}$ and $w \in \{0,...,N_W-1\}$.

The virtual power and delay points are maintained in the same path order. The angle indices are computed from the virtual power points and reused for the corresponding virtual delay points. Both matrices are initialized to -1, and paths are processed in ascending order of power using the same ordering. When multiple paths occupy the same angle bin, the last processed path overwrites both entries, so that the normalized power and delay of the same strongest path are retained. The mask is set to one for occupied bins and zero otherwise. 

During model training, we first represent the real channel labels as virtual power and delay points, and then project them onto the normalized power $\mathbf{D}_p$, normalized delay $\mathbf{D}_d$, and mask $\mathbf{M}$ matrices. Foundation models learn how to predict normalized power, normalized delay, and mask matrices from DT environments. Therefore, using the normalized power matrix $\mathbf{D}_p$ as an example, after the foundation model completes online prediction, the result must be reprojected onto the virtual power points. Specifically, when $[\mathbf{\hat M}]_{h,w}\geq 0.5$, the entry at $h$-th row, $w$-th column in $\mathbf{\hat D}_p$ is considered valid and can be reprojected to a virtual power point. Assuming it corresponds to the $l$-th channel path, we can get the pitch angle $\hat \phi^{pit}_{h,w}= (1-\frac{h}{N_H}) \phi_{\text{fov}}^{el, D}-|\phi_{\text{down}}^{el, D}|$ and the azimuth angle $\hat \phi^{az}_{h,w}=\pi(1-\frac{2 w}{N_W})$ according to Eq. (\ref{project}). \footnote{For a $180^\circ$ azimuth angle range, the continuous column coordinate is $\frac{N_W}{2}\left(1- \frac{2\operatorname{atan2}(y_{l,p},x_{l,p})}{\pi}\right)$, and the reprojected azimuth angle is $\hat{\phi}^{\mathrm{az}}_{h,w}=\frac{\pi}{2}\left(1-\frac{2w}{N_W}\right)$.}
The relationship between the elevation AoD and the pitch angle is $\hat \phi^{el,D}_{l}=\pi/2-\hat \phi^{pit}_{h,w}$. The azimuth AoD $\hat \phi^{az,D}_{l}$ is equal to the azimuth angle $\hat \phi^{az}_{h,w}$. Meanwhile, the power of the $l$-th path can be calculated from the predicted normalized distance $\hat d_{l,p}=[\mathbf{\hat D}_{p}]_{h,w}$ by solving the inverse operation of Eq.(\ref{CE}). The delay is recovered analogously from $\hat d_{l,d}=[\mathbf{\hat D}_{d}]_{h,w}$ via the inverse of Eq.(\ref{CE}), using the same angle indices and mask as for power.

\begin{figure*}[t]
  \centering
  \includegraphics[width=0.95\textwidth]{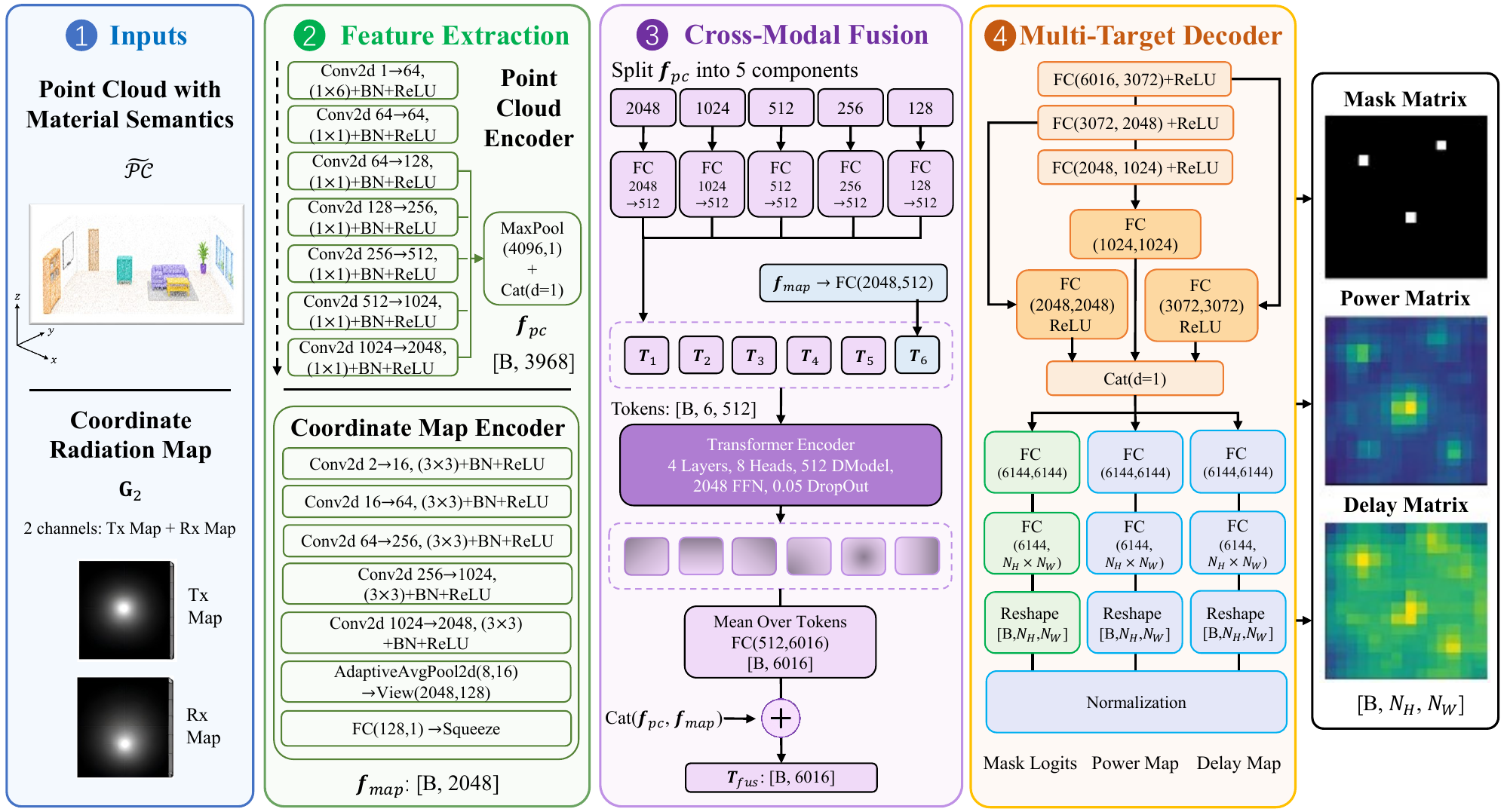}
  \caption{The architecture of the generator network.}
  \label{fig:generator_framework}
\end{figure*}

\subsection{Generative Transformer Architecture}
In this subsection, we introduce the generative Transformer in detail. The core of the generative Transformer lies in combining the Transformer's global perception capabilities with the high-fidelity generation capabilities of a generative adversarial network (GAN), aiming to generate multipath distribution parameters that are highly consistent with real radio wave propagation laws and well-matched to the physical scene \cite{channelgan}. Specifically, we design a generator and a discriminator based on the Transformer encoder architecture, and the two networks predict discrete PAS and DAS through adversarial training. Then, we present pre-training and fine-tuning methods for the generative Transformer. Although the Tx and Rx parameters describe the same channel, their distributions in the AoD and AoA domains typically differ. We employ separate generative Transformers to specialize in the respective distributions, support side-specific use of channel knowledge, and allow model capacity to be configured for each output domain. For simplicity, we use the generative Transformer on the Tx side as an example. The Rx side is similar.

\subsubsection{Generator Network for Generative Transformer}
As shown in Fig. \ref{fig:generator_framework}, the generator is responsible for mapping the DT environment to discrete PAS and DAS. The input of the generator includes a coordinate radiation map $\mathbf{G}_2$ with Tx and Rx locations and a point cloud $\tilde{\mathcal{PC}} $ with material semantics. The generator network directly predicts the normalized power $\mathbf{\hat D}_p$, normalized delay $\mathbf{\hat D}_d$, and mask $\mathbf{\hat M}$ matrices. The proposed generator consists of four key components: a point cloud encoder, a coordinate map encoder, a cross-modal Transformer fusion module, and a multi-task decoder.

Inspired by the classical PointNet~\cite{pointnet,pointnet_TAP}, the point cloud encoder extracts features at five scales and aggregates them into a global representation $\mathbf{f}_{pc}\in\mathbb{R}^{31S\times1}$. Denote $S$ as the base feature dimension. In parallel, a convolutional neural network (CNN) encodes the dual-channel coordinate radiation map into a link-state representation $\mathbf{f}_{map}\in\mathbb{R}^{16S\times1}$. For cross-modal fusion, $\mathbf{f}_{pc}$ is decomposed into five scale-aware tokens, while $\mathbf{f}_{map}$ forms an additional link-state token. The resulting six tokens are projected to a common $T$-dimensional space and processed by a Transformer encoder \cite{Transformer}. The mean pooled Transformer output is projected and residually combined with the concatenated point cloud and coordinate map features. Finally, the multi-task decoder jointly predicts $\hat{\mathbf{D}}_p$, $\hat{\mathbf{D}}_d$, and $\hat{\mathbf{M}}$, which respectively represent multipath power, delay, and path existence on the angular grid.

\subsubsection{Discriminator Network for Generative Transformer}
\begin{figure}[t]
  \centering
  \includegraphics[width=0.48\textwidth]{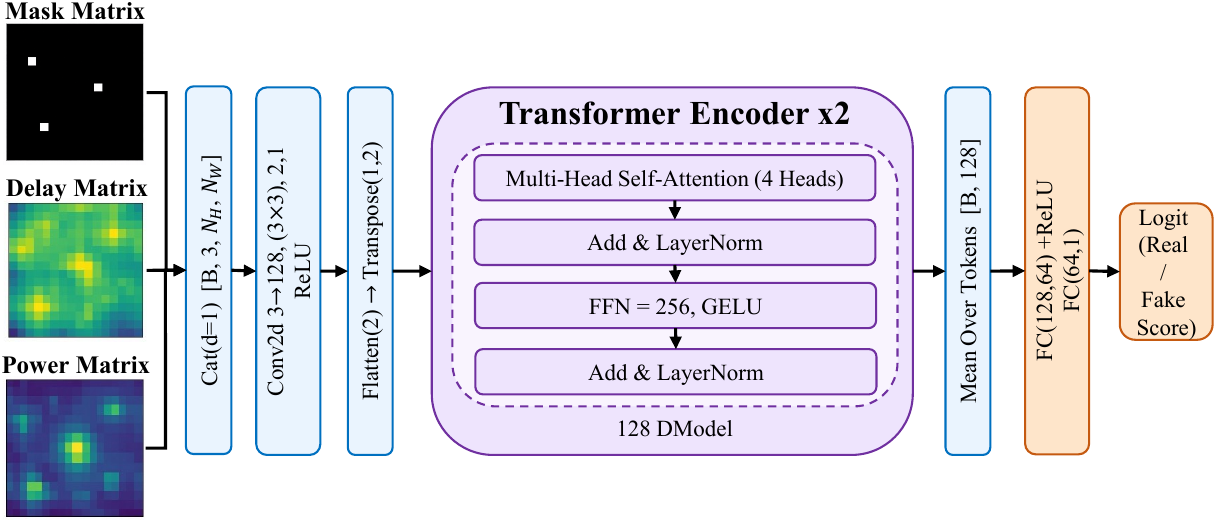}
  \caption{The architecture of the discriminator network.}
  \label{fig:discriminator_framework}
\end{figure}

In the adversarial training process, a discriminator is introduced to regularize the generator from the distributional perspective. While the generator's loss can constrain the element-wise accuracy of the predicted power, delay, and mask matrices, it may be insufficient to fully capture the structural distribution of multipath components. Hence, the discriminator is designed to distinguish the generated PAS and DAS from the ground-truth ones, encouraging the generator to produce parameter distributions that are not only numerically accurate but also statistically consistent with realistic multipath propagation.

In Fig.~\ref{fig:discriminator_framework}, the predicted or ground-truth matrices are concatenated as a three-channel input $\mathbf{D}_c = \operatorname{Concat}(\mathbf{D}_p,\mathbf{D}_d,\mathbf{M}) \in \mathbb{R}^{3\times N_H\times N_W}$. The discriminator consists of three parts: a convolutional embedding layer, a Transformer encoder, and a classification head. The convolutional embedding layer embeds and downsamples $\mathbf{D}_c$, after which the embedded feature map is flattened into spatial tokens. A Transformer encoder captures long-range correlations among different angle-grid regions, and mean pooling followed by a fully connected classification head produces a scalar real/fake logit, which indicates whether the input PAS/DAS are from the real labels or generated by the generator network. Therefore, the discriminator encourages the generator to produce consistent joint PAS/DAS distributions and path existence patterns.

\subsubsection{Training Strategy and Loss Functions for Generative Transformer}
To improve both numerical accuracy and distributional realism of the generated channel parameters, we adopt a two-stage adversarial training strategy. The overall training process consists of a pre-training stage and a fine-tuning stage. Unlike conventional pre-training schemes that rely solely on reconstruction losses, adversarial learning is incorporated in both stages \cite{GAN_my}. The key difference between the two stages lies in whether the Chamfer distance (CD) loss \cite{cd_loss} is introduced to enforce geometric consistency between the predicted and ground-truth virtual power and delay point sets after reprojection.

In each training iteration, the discriminator and generator are optimized alternately. Firstly, the discriminator is updated by distinguishing the ground-truth PAS and DAS from the generated ones. The real samples are composed of the ground-truth normalized power ${\mathbf{D}}_{p}$, normalized delay ${\mathbf{D}}_{d}$, and mask ${\mathbf{M}}$ matrices, while the fake samples $\hat{\mathbf{D}}_{p}$, $\hat{\mathbf{D}}_{d}$, $\hat{\mathbf{M}}$ are predicted by the generator. The discriminator is trained using the binary cross-entropy (BCE) loss:
\begin{equation} 
\begin{aligned}
\mathcal{L}_{D} = &\mathcal{L}_{\rm BCE}\Bigl(\mathcal{D}_{net}(\mathbf{D}_{p},\mathbf{D}_{d},\mathbf{M}),1\Bigl) + \\
&\mathcal{L}_{\rm BCE}\Bigl(\mathcal{D}_{net}(\hat{\mathbf{D}}_{p},\hat{\mathbf{D}}_{d},\hat{\mathbf{M}}),0\Bigl),
\end{aligned}
\end{equation} 
where $\mathcal{D}_{net}(\cdot)$ denotes the discriminator network.

After updating the discriminator, its parameters are frozen, and the generator is optimized. The generator loss comprises a reconstruction term, an adversarial term, and an additional CD loss term during the fine-tuning stage. Specifically, the reconstruction loss is defined as
\begin{equation} 
\mathcal{L}_{\rm REC} = w_p\mathcal{L}^{p}_{\rm MAE} + w_d\mathcal{L}^{d}_{\rm MAE} + \frac{w_m}{2} \left(\mathcal{L}_{\rm BCE}^{m}
+ \mathcal{L}_{\rm MAE}^{m} \right),
\end{equation} 
where $\mathcal{L}^{p}_{\rm MAE}$ and $\mathcal{L}^{d}_{\rm MAE}$ are the mean absolute error (MAE) losses for the normalized power and normalized delay matrices, respectively. Denote $w_p$, $w_d$ and $w_m$ as the hyperparameter weights. Invalid entries in the ground-truth matrices are masked out by assigning the corresponding predicted entries to the invalid value before computing the MAE loss. Losses $\mathcal{L}_{\rm BCE}^{m}$ and $\mathcal{L}_{\rm MAE}^{m}$ are used to supervise the mask matrix. The weighted BCE loss mitigates the severe imbalance between valid and invalid angle-grid numbers, while the weighted MAE loss further improves the numerical accuracy of path-existence prediction. The adversarial loss of the generator is 
\begin{equation} 
\mathcal{L}_{\rm ADV} = \mathcal{L}_{\rm BCE} \left( \mathcal{D}_{net}(\hat{\mathbf{D}}_{p},\hat{\mathbf{D}}_{d},\hat{\mathbf{M}}),1 \right),
\end{equation} 
which encourages the generator to produce PAS and DAS distributions that can be classified as real by the discriminator. In a word, the generator is trained with reconstruction and adversarial constraints during the pre-training stage:
\begin{equation} 
\mathcal{L}_{G}^{\rm pre} = \lambda_{\rm REC}\mathcal{L}_{\rm REC} + (1-\lambda_{\rm REC})\mathcal{L}_{\rm ADV}.
\end{equation} 
where $\lambda_{\rm REC}$ is a hyperparameter that balances reconstruction and adversarial losses. This stage stabilizes the mapping from the DT environment to the normalized power, normalized delay, and mask matrices.

During the fine-tuning stage, the predicted matrices are reprojected into virtual point sets, and a permutation-invariant CD loss enforces their geometric consistency with the ground-truth sets. Taking the virtual power points as an example, the CD loss is calculated as follows:
\begin{equation}
\begin{aligned}
\mathcal{L}_{CD}^p=&\frac{1}{|\mathcal{\hat P}_{p}|} \sum_{{\mathbf{\hat p}}_p \in \mathcal{\hat P}_{p}} \min _{{\mathbf{p}}_p \in \mathcal{P}_{p}}\|{\mathbf{\hat p}}_p-{\mathbf{p}}_p\|_2^2+ \\
&\frac{1}{|\mathcal{P}_{p}|} \sum_{ {\mathbf{p}}_p \in \mathcal{P}_{p} } \min_{ {\mathbf{\hat p}}_p \in \mathcal{\hat P}_{p}}\| {\mathbf{\hat p}}_p-{\mathbf{p}}_p \|_2^2,
\label{loss_CD}
\end{aligned}
\end{equation}
where ${\mathbf{\hat p}}_p \in \mathcal{\hat P}_{p}$ is the reprojected virtual power point from the output of the generator network and ${\mathbf{p}}_p \in \mathcal{P}_{p}$ is the real virtual power point from the ground-truth path parameters. The total CD loss is $\mathcal{L}_{\rm CD} = \left( \mathcal{L}_{\rm CD}^{p} + \mathcal{L}_{\rm CD}^{d} \right)/2$, where $\mathcal{L}_{\rm CD}^{d} $ is the CD loss at the virtual delay points. The fine-tuning loss is
\begin{equation} 
\mathcal{L}_{G}^{\rm fine} = \lambda_{\rm REC} \left( \mathcal{L}_{\rm REC} + \lambda_{\rm CD}\mathcal{L}_{\rm CD} \right)
+ (1-\lambda_{\rm REC})\mathcal{L}_{\rm ADV}.
\end{equation} 
where $\lambda_{\rm CD}$ is a hyperparameter. Compared with the pre-training, the fine-tuning further constrains the geometric consistency of the predicted multipath structure in the virtual point space, improving the spatial alignment of the generated PAS/DAS representations. Overall, the proposed training strategy combines element-wise reconstruction, mask sparsity supervision, adversarial distribution regularization, and geometry-consistency point set refinement. This enables the generator to produce accurate and physically plausible channel parameters on the angle grid.

\subsection{Path Alignment and Channel Reconstruction}
By utilizing generative Transformers, we can independently predict the channel parameters for the same channel sample on both the Tx and Rx sides. However, since the multipath parameters for the same channel are generated independently, the results obtained on the Tx and Rx sides exhibit discrepancies, such as inconsistent numbers of paths and disordered path sequences, and therefore cannot be directly used to reconstruct geometric channel models. Therefore, based on Hungarian matching, we propose a statistically calibrated path pairing strategy. Specifically, the delay and power gating thresholds and the unassignment cost are calibrated solely from the cross-side prediction consistency observed on the training set.

Specifically, for the $n$-th channel sample from the training set, let the predicted Tx-side and Rx-side multipath sets be denoted by
\begin{equation}
\begin{aligned}
&\hat{\mathcal{P}}^{\mathrm{Tx}}_n
=
\left\{
\left(
\hat{\alpha}^{\mathrm{Tx}}_{n,l},\,
\hat{\tau}^{\mathrm{Tx}}_{n,l},\,
\hat{\phi}^{az,D}_{n,l},\,
\hat{\phi}^{el,D}_{n,l}
\right)
\right\}_{l=1}^{L^\mathrm{Tx}_n}, 
\\
&\hat{\mathcal{P}}^{\mathrm{Rx}}_n
=
\left\{
\left(
\hat{\alpha}^{\mathrm{Rx}}_{n,l},\,
\hat{\tau}^{\mathrm{Rx}}_{n,l},\,
\hat{\phi}^{az,A}_{n,l},\,
\hat{\phi}^{el,A}_{n,l}
\right)
\right\}_{l=1}^{L^\mathrm{Rx}_n},
\end{aligned}
\end{equation}
where $L^\mathrm{Tx}_n$ and $L^\mathrm{Rx}_n$ denote the numbers of predicted multipath components at the Tx and Rx sides, respectively, which are generally unequal. For the same propagation path, the departure and arrival angles differ, while the propagation delay and path power should remain approximately consistent. Therefore, the Tx–Rx path alignment is formulated as a correspondence-free matching problem based on delay and power consistency.

\subsubsection{Statistical Calibration from Training Results}
Firstly, we perform statistical analysis on the predictions for the training set samples to estimate the error scale. Estimating the error scales from the training predictions avoids test set information leakage and makes the calibrated parameters available before model deployment. Let $\mathcal{D}_{\mathrm{train}} $ denote the set of training samples used for calibration. For the $i$-th Tx-side path in sample $n\in\mathcal{D}_{\mathrm{train}}$, we can construct the proxy delay residual as the nearest-neighbor difference:
\begin{equation}
\label{eq:rt_def}
\tilde r^{\tau}_{n,i}
= \min_{1\leq j\leq L^{\mathrm{Rx}}_n}\left| \hat{\tau}^{\mathrm{Tx}}_{n,i} - \hat{\tau}^{\mathrm{Rx}}_{n,j} \right|,
\end{equation}
and similarly, the proxy power residual is defined as

\begin{equation}
\label{eq:rp_def}
\tilde r^{P}_{n,i} = \min_{1\leq j\leq L^{\mathrm{Rx}}_n}\left| \hat{P}^{\mathrm{Tx}}_{n,i} - \hat{P}^{\mathrm{Rx}}_{n,j} \right|,
\end{equation}
where $\hat{P}^{\mathrm{Tx}}_{n,i}$ represents the path power in dB domain, i.e., $\hat{P}^{\mathrm{Tx}}_{n,i}=10\log_{10}(\hat{\alpha}^{\mathrm{Tx}}_{n,i})$. The same applies to $\hat{P}^{\mathrm{Rx}}_{n,j}$. The minimizing Rx-side paths in Eq. (\ref{eq:rt_def}) and Eq. (\ref{eq:rp_def}) are not required to be identical, because the two statistics are independently constructed to calibrate the marginal gating tolerances in the delay and power domains rather than to establish path correspondence during calibration. These feature-wise nearest-neighbor discrepancies characterize the empirical cross-side proximity of the two independently predicted path sets in the delay and power domains. 

By collecting all proxy residuals over the training set, we can obtain the residual vectors:
\begin{equation}
\begin{aligned}
&\mathbf{r}_\tau  =\left[\tilde{r}_{n, i}^\tau\right]_{n \in \mathcal{D}_{\mathrm{train}}, 1 \leq i \leq L^{\mathrm{Tx}}_n} \in \mathbb{R}^{N_r}, \\
&\mathbf{r}_P  =\left[\tilde{r}_{n, i}^P\right]_{n \in \mathcal{D}_{\mathrm{train}}, 1 \leq i \leq L^{\mathrm{Tx}}_n} \in \mathbb{R}^{N_r},
\end{aligned}
\end{equation}
where $N_r=\sum_{n \in \mathcal{D}_{\mathrm{train}}}L^{\mathrm{Tx}}_n$ denotes the total number of Tx-side predicted paths in the training set. To obtain robust normalization factors for the dominant discrepancy distributions, the median absolute deviation (MAD) is adopted:
\begin{equation}
\begin{aligned}
\label{eq:sigma_tau_mad}
&s_\tau=\max \left\{c_{\mathrm{MAD}} \operatorname{median}\left(\left|\mathbf{r}_\tau-\operatorname{median}\left(\mathbf{r}_\tau\right) \times \mathbf{1}\right|\right), \varepsilon_\tau\right\}, \\ 
&s_P=\max \left\{c_{\mathrm{MAD}} \operatorname{median}\left(\left|\mathbf{r}_P-\operatorname{median}\left(\mathbf{r}_P\right) \times \mathbf{1}\right|\right), \varepsilon_P\right\},
\end{aligned}
\end{equation}
where $s_{\tau} $ and $s_{P} $ are scaled MAD-based robust normalization factors for the delay and power discrepancies, respectively. Denote $\mathrm{median}(\cdot)$ as the median operation and $\mathbf{1}$ as an all-one vector with the same dimension as the corresponding residual vector. In addition, $\varepsilon_\tau$ and $\varepsilon_P$ are small positive constants introduced to prevent numerical instability when the empirical MAD approaches zero. The scaled MAD provides robust normalization that is insensitive to extreme nearest-neighbor discrepancies and heavy-tailed samples.

Next, a quantile-based gating strategy is introduced. Given a marginal quantile level $q \in (0,1)$, the empirical quantile thresholds are defined as $q_{\tau} = Q_{q}\!\left( \mathbf{r}_\tau \right)$ and $q_{P} = Q_{q}\!\left(\mathbf{r}_P\right)$, where $Q_q(\cdot)$ denotes the empirical $q$-quantile. These thresholds provide conservative and data-driven upper bounds on empirically admissible cross-side discrepancies without requiring correspondence labels. The corresponding dimensionless tolerance factors are $k_\tau=\frac{q_\tau}{s_\tau}$ and $k_P=\frac{q_P}{s_P}$. Here, $q_{\tau} $ and $q_{P} $ serve as the feature-specific gating thresholds, while $k_{\tau} $ and $k_{P} $ describe the same thresholds in normalized scale units.

\subsubsection{Gated Cost Construction and Hungarian Assignment}
For the $n$-th test set sample, we first calculate the delay and power residuals between the $i$-th Tx-side path and the $j$-th Rx-side path as
\begin{equation}
\Delta \tau_{n,i,j}=\hat{\tau}_{n,i}^{\mathrm{Tx}}-\hat{\tau}_{n,j}^{\mathrm{Rx}}, \quad 
\Delta P_{n,i,j}=\hat{P}_{n,i}^{\mathrm{Tx}}-\hat{P}_{n,j}^{\mathrm{Rx}}.
\end{equation}
The feasible candidate set is given by quantile-based gating:
\begin{equation}
\mathcal{G}_n=\left\{(i, j): \left|\Delta \tau_{n, i, j}\right| \leq q_\tau,\left|\Delta P_{n, i, j}\right| \leq q_P\right\} .
\end{equation}
Next, for each candidate pair ($i$, $j$), we can define normalized discrepancies as $z_{n, i, j}^\tau=\frac{\Delta \tau_{n, i, j}}{s_\tau}$ and $z_{n, i, j}^P=\frac{\Delta P_{n, i, j}}{s_P}$. Hence, the matching cost between the $i$-th Tx path and the $j$-th Rx path is formulated as
\begin{equation}
c_{n,i,j}= \begin{cases}w_\tau \rho_\kappa\left(z_{n,i,j}^\tau\right)+w_P \rho_\kappa\left(z_{n,i,j}^P\right), & (i,j) \in \mathcal{G}_n, \\ +\infty, & (i,j) \notin \mathcal{G}_n,\end{cases}
\end{equation}
where $w_\tau $ and $w_P $ are the weighting coefficients of delay and power, respectively. To suppress the influence of abnormal predictions and residual outliers, the Huber robust loss is 
\begin{equation}
\rho_\kappa(z)= \begin{cases}\frac{1}{2} z^2, & |z| \leq \kappa, \\ \kappa\left(|z|-\frac{\kappa}{2}\right), & |z|>\kappa,\end{cases}
\end{equation}
where $\kappa$ is the transition parameter. The normalized delay and power discrepancies are penalized with the Huber loss, which is quadratic for small residuals and linear for large ones. 

Let $o_{n,i,j}\in\{0,1\}$ be a binary assignment variable, where $o_{n,i,j}=1$ indicates that the $i$-th Tx-side path is assigned to the $j$-th Rx-side path. To allow paths without reliable counterparts to remain unmatched, an unassignment cost $C_u$ is introduced for each unmatched Tx-side or Rx-side path. The Tx-Rx path alignment is formulated as
\begin{equation}
\begin{aligned}
\mathbf O_n^\star =\arg\min_{\mathbf O_n} &\sum_{i=1}^{L_n^{\mathrm{Tx}}} \sum_{j=1}^{L_n^{\mathrm{Rx}}} o_{n,i,j}c_{n,i,j}\\
&+C_u ( L_n^{\mathrm{Tx}}+L_n^{\mathrm{Rx}} -2\sum_{i=1}^{L_n^{\mathrm{Tx}}} \sum_{j=1}^{L_n^{\mathrm{Rx}}} o_{n,i,j} ),\\
\mathrm{s.t.}\quad
&\sum_{j=1}^{L_n^{\mathrm{Rx}}}o_{n,i,j}\leq 1,
\quad i=1,\ldots,L_n^{\mathrm{Tx}},\\
&\sum_{i=1}^{L_n^{\mathrm{Tx}}}o_{n,i,j}\leq 1,
\quad j=1,\ldots,L_n^{\mathrm{Rx}},\\
&o_{n,i,j}\in\{0,1\},
\quad \forall i,j,
\label{eq_ass}
\end{aligned}
\end{equation}
where $\mathbf O_n=[o_{n,i,j}] \in\{0,1\}^{L_n^{\mathrm{Tx}}\times L_n^{\mathrm{Rx}}}$ is the binary assignment matrix. The first term measures the total cost of the assigned path pairs, while the second term penalizes unmatched Tx-side and Rx-side paths. The one-to-one constraints prevent repeated assignments and naturally support unequal path numbers at the two sides. Specifically, the unassignment cost $C_u$ is defined as
\begin{equation}
C_u = \beta \left[ w_{\tau}\rho_{\kappa}(k_{\tau}) + w_{P}\rho_{\kappa}(k_{P}) \right],
\end{equation}
where $\beta$ is a margin parameter controlling the tradeoff between assigning a feasible path pair and leaving the corresponding paths unmatched. The resulting matched path set is
$\mathcal A_n^\star=\{(i,j):o_{n,i,j}^\star=1\}$. The optimization in Eq. (\ref{eq_ass}) is a partial rectangular linear assignment problem and can be solved through Hungarian-based bipartite matching.

\subsubsection{Complete Path and Channel Reconstruction}
After path alignment, for each matched pair $(i, j)\in \mathcal{A}_n^{\star}$, the delay and power of the reconstructed path are obtained by averaging the two independently predicted values:
\begin{equation}
\hat{\tau}_{n,l}=\frac{\hat{\tau}_{n,i}^{\mathrm{Tx}}+\hat{\tau}_{n,j}^{\mathrm{Rx}}}{2}, \quad
\hat{\alpha}_{n,l} = \frac{\hat{\alpha}_{n,i}^{\mathrm{Tx}} +\hat{\alpha}_{n,j}^{\mathrm{Rx}}}{2},
\end{equation}
where $l$ indexes the reconstructed complete paths. Together with the departure and arrival angular parameters, the final six-dimensional path representation is constructed as
\begin{equation}
\mathcal{\hat P}_{n}
=
\left\{
\left(
\hat{\alpha}_{n,l},\,
\hat{\tau}_{n,l},\,
\hat{\phi}^{az,D}_{n,l},\,
\hat{\phi}^{el,D}_{n,l},\,
\hat{\phi}^{az,A}_{n,l},\,
\hat{\phi}^{el,A}_{n,l}\,
\right)
\right\}_{l=1}^{L^\mathrm{All}_n},
\end{equation}
where $L^\mathrm{All}_n$ is the cardinality of set $\mathcal{A}_n^{\star}$. Thus, the proposed path alignment module converts independently predicted Tx-side and Rx-side multipath parameters into complete path representations that can be used for channel reconstruction.

In this paper, we employ a geometric channel model and focus on the channels across different subcarriers in an orthogonal frequency division multiplexing (OFDM) system \cite{mmwave_health}. Let $B$ denote the channel bandwidth and $N_f$ denote the number of subcarriers. Given the $L^\mathrm{All}_n$ valid matched paths, we can reconstruct the wideband channel on the $k$-th subcarrier as
\begin{equation} 
\begin{aligned}
\hat{\mathbf{H}}_n[k]=&\sum_{l=1}^{L^\mathrm{All}_n}\sqrt{\frac{\hat\alpha_{n,l}}{N_f}}e^{j(\psi_l-\frac{2\pi k \hat\tau_{n,l} B}{N_f})}\\
&{\mathbf{a}}_{\text{Rx}}(\hat\phi^{az,A}_{n,l},\hat \phi^{el,A}_{n,l}){\mathbf{a}}_{\text{Tx}}^H(\hat\phi^{az,D}_{n,l},\hat\phi^{el,D}_{n,l}),
\label{channel_model} 
\end{aligned}
\end{equation} 
where ${\mathbf{a}}_{\text{Rx}}(\hat\phi^{az,A}_l,\hat \phi^{el,A}_l)$ and ${\mathbf{a}}_{\text{Tx}}(\hat\phi^{az,D}_l,\hat\phi^{el,D}_l)$ are the steering vectors of uniform planar arrays (UPA). Denote $(\cdot)^H$ as the conjugate transpose. Since the proposed method does not predict the initial phases, $\psi_l$ is set to zero for both the ground-truth and reconstructed channels.

\section{Simulation and Dataset Construction}
\begin{figure}[t]
\centering
\includegraphics[width=0.34\textwidth]{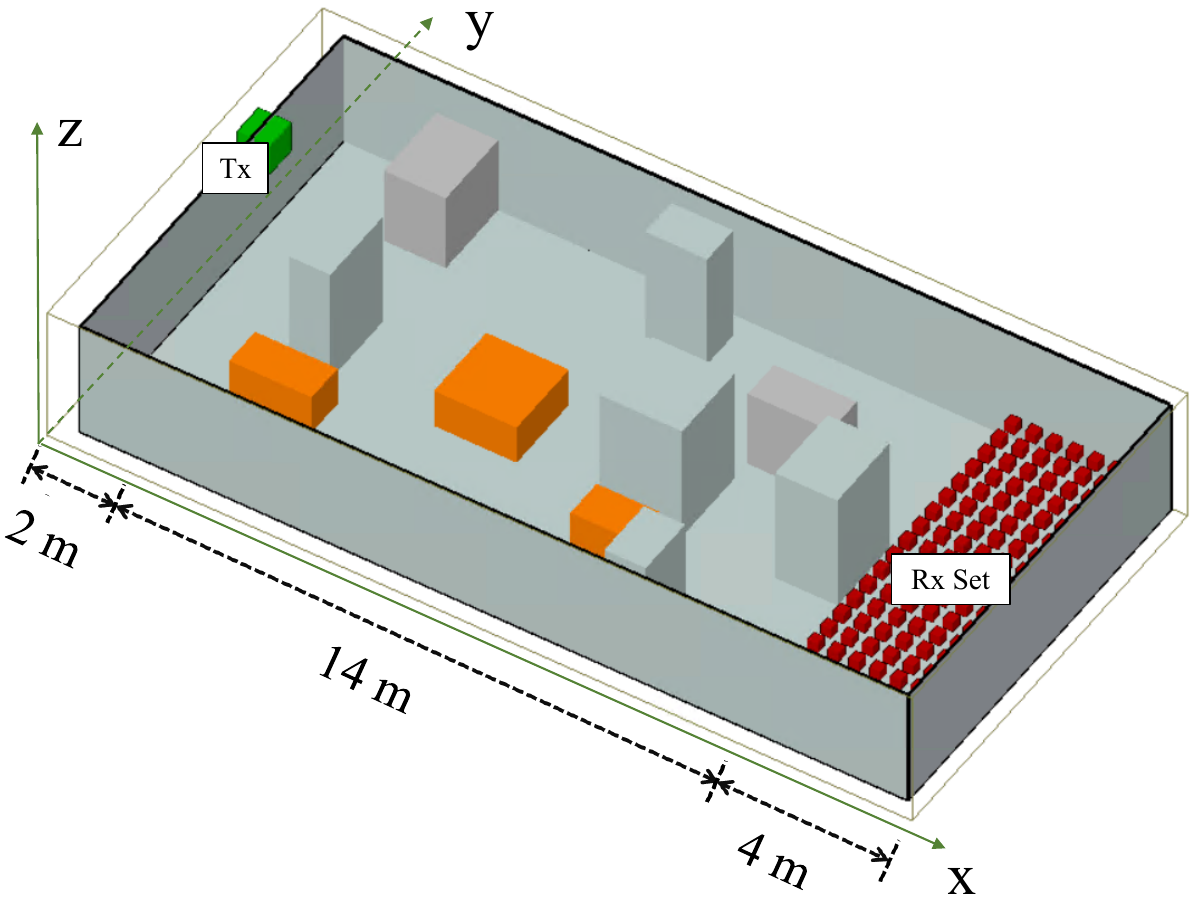}
\caption{A constructed indoor office communication scene for simulation.}
\label{indoor_scene}
\end{figure}

In this section, we describe the dataset construction and parameter settings for ChannelFM-GT.

\subsection{Scene Modeling and Channel Simulation}
\emph{1) Scene Modeling Settings:} We construct $N_{scene}=300$ indoor office environments using the 3D modeling software Blender \cite{blender}. Each room has fixed dimensions of 20 \text{m} $\times$ 10 \text{m} $\times$ 3 \text{m}. As illustrated in Fig. \ref{indoor_scene}, the region from 2 \text{m} to 16 \text{m} along the X-axis of the room is designated for the random placement of scatterers. This region is partitioned into 2 \text{m} $\times$ 2 \text{m} cells, from which 8 to 12 cells are randomly selected in each scene. Scatterers are then placed in the selected cells to generate diverse indoor layouts and propagation conditions. For each scatterer, the length and width are independently selected from $\{1, 1.5, 2\}$ \text{m}, while the height is chosen from $\{1, 2, 3\}$ \text{m}. A scatterer with a height of 3 \text{m} is modeled as a concrete wall column. For other heights, the material is randomly configured as wood or metal. The walls, floor, and ceiling are all modeled as concrete. The right side of the office is reserved for Rx deployment.

\emph{2) Channel Simulation:} We employ the commercial ray tracing simulator Wireless InSite \cite{wireless_insite} to generate the mmWave channel data. The consistency between propagation characteristics simulated by Wireless InSite and those obtained from channel measurements has been demonstrated in prior work \cite{zhiqiang}. To maintain consistency between the environmental representation and the channel propagation, each scene created in Blender, including the dimensions, locations, and material properties of all scatterers, is reproduced in Wireless InSite. The Tx is fixed at (0, 7, 2.5) \text{m}. In each scene, 133 Rx locations are arranged on a 7 $\times$ 19 grid with a spacing of 0.5 \text{m}, while the Rx height is fixed at 1 \text{m}.

We generate 39900 channel samples from 300 indoor scenes. We split the dataset at the channel-sample level into 31920 training samples (80\%) and 7980 test samples (20\%). Different Rx-location samples from the same scene may appear in both subsets. To further evaluate generalization, we construct an additional reserved dataset containing 7980 channel samples from 60 previously unseen indoor scenes with geometric and material configurations similar to those used for training and test. The main parameters used for ray tracing data generation and communication system simulation are shown in Table \ref{wi_para}.

\begin{table}[t]
\centering
\caption{Channel Simulation Parameters.}
\label{wi_para}
\renewcommand{\arraystretch}{}
\setlength{\tabcolsep}{10pt}
\begin{tabular}{l c}
\toprule
\textbf{Parameters} & \textbf{Value} \\
\midrule
Carrier Frequency                              & 28 GHz          \\
Antenna Type                                   & UPA             \\
Number of Tx Antennas (Horizontal $\times$ Vertical) & $16\times4$    \\
Number of Rx Antennas (Horizontal $\times$ Vertical) & $4\times4$    \\
Antenna Interval                               & 0.5 wave-length  \\
Bandwidth                                      & 0.5 GHz            \\
OFDM Subcarriers                               & 512             \\
Propagation Model                              & X3D             \\
Maximum Number of Paths                        & 25              \\
\bottomrule
\end{tabular}
\end{table}

\subsection{Method Parameters Setup}
\emph{1) Environment and Channel Representation Parameters:} In the construction of the coordinate radiation map, the pixel resolution $L_c \times L_r$ is 200 $\times$ 100. For each Tx/Rx node, the radius of the circular region is $R_n = 5$. In the construction of the 3D point cloud, we utilize the Trimesh library \cite{trimesh} to convert the 3D scenes generated by Blender into point clouds. Each scene is sampled with $N_{pc}=4096$ points to characterize the spatial distribution of environmental objects. For the DT-oriented channel representation, we set $K_p=1$, $W_p=1/4$, and $E_p=1$ for virtual power point transformation. Meanwhile, we set $K_d=1$, $W_d=2$, and $E_d=1$ for virtual delay point transformation. For path alignment, we set $q=0.99$, $w_{\tau}=w_{P}=1$, $\kappa=1$, $\beta=2$ and the conventional factor $c_{\mathrm{MAD}}=1.4826$.

\emph{2) Generative Transformer Parameters at the Tx-side:} The dimensions of the normalized power $\mathbf{D}_p$, normalized delay $\mathbf{D}_d$, and mask $\mathbf{M}$ matrices are both $N_H=54$ rows and $N_W=180$ columns at the Tx-side. The feature dimensions are $S=128$ and $T=512$. The detailed network parameters for the generator and discriminator on the Tx-side are shown in Fig. \ref{fig:generator_framework} and Fig. \ref{fig:discriminator_framework}, respectively. The generator's outputs are normalized and then scaled to a predefined physical range to ensure numerical interpretability. In the reconstruction loss, hyperparameter weights $w_p=0.5$, $w_d=0.5$, and $w_m=1$. To counteract class imbalance, the positive sample weight is set to 20 in both the weighted BCE $\mathcal{L}_{\rm BCE}^{m}$ and weighted MAE $\mathcal{L}_{\rm MAE}^{m}$ losses. During pre-training and fine-tuning, the weights $\lambda_{\text{REC}}$ and $\lambda_{\text{CD}}$ are 0.99 and 1, respectively. The pre-training epoch is 100, and the fine-tuning epoch is 100. For the Adam optimizer, we set the generator learning rate to $1.5\times 10^{-4}$, the discriminator learning rate to $2\times 10^{-4}$, and the batch size to 22.

\emph{3) Generative Transformer Parameters at the Rx-side:} Using the Tx-side model as a backbone, the Rx-side generative Transformer retains a similar overall architecture. Therefore, we mainly introduce the differences between Rx-side and Tx-side models. The normalized power matrix, normalized delay matrix, and mask matrix become $N_H=76$ rows and $N_W=360$ columns at the Rx-side. Under the constructed scenes and system configurations, Tx-side azimuth AoDs occupy the forward $180^\circ$, whereas Rx-side azimuth AoAs span $360^\circ$. Additionally, for the Rx-side generator, the cross-modal fusion Transformer contains 6 encoder layers, 16 attention heads, and a feed-forward dimension of 3072. During training, the Rx-side model uses a batch size of 32 and learning rates of $1\times 10^{-4}$ for both the generator and discriminator. In addition, hyperparameter weights $w_m=100$ and $\lambda_{\text{CD}}=100$. The positive sample weight is set to 40 in both the $\mathcal{L}_{\rm BCE}^{m}$ and $\mathcal{L}_{\rm MAE}^{m}$. 
 
\section{Results and Discussions}
\subsection{Convergence Analysis}
\begin{figure*}[t]
\centering
\subfloat[Tx-side Loss]{
    \includegraphics[width=0.42\textwidth]{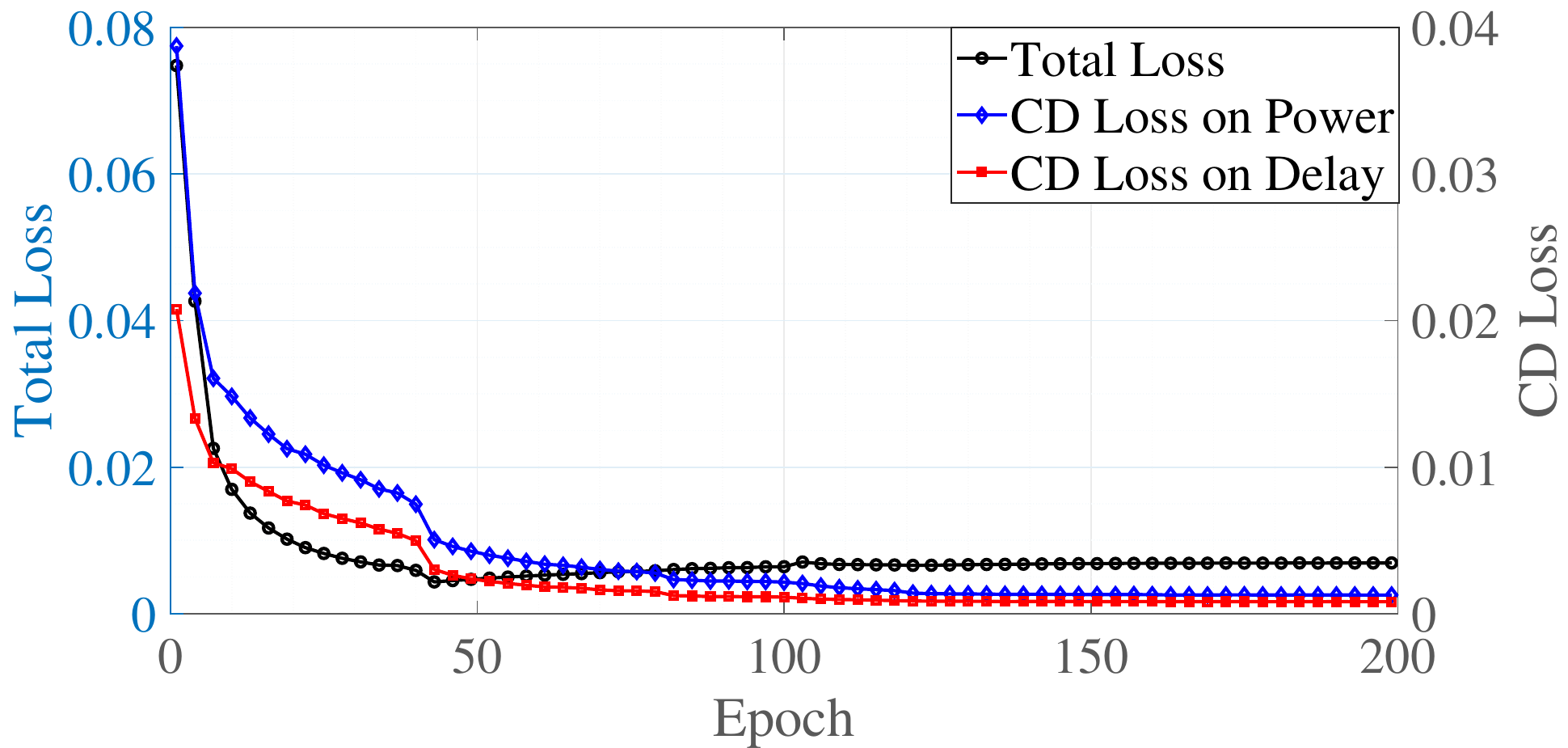}}
\hfil
\subfloat[Rx-side Loss]{
    \includegraphics[width=0.42\textwidth]{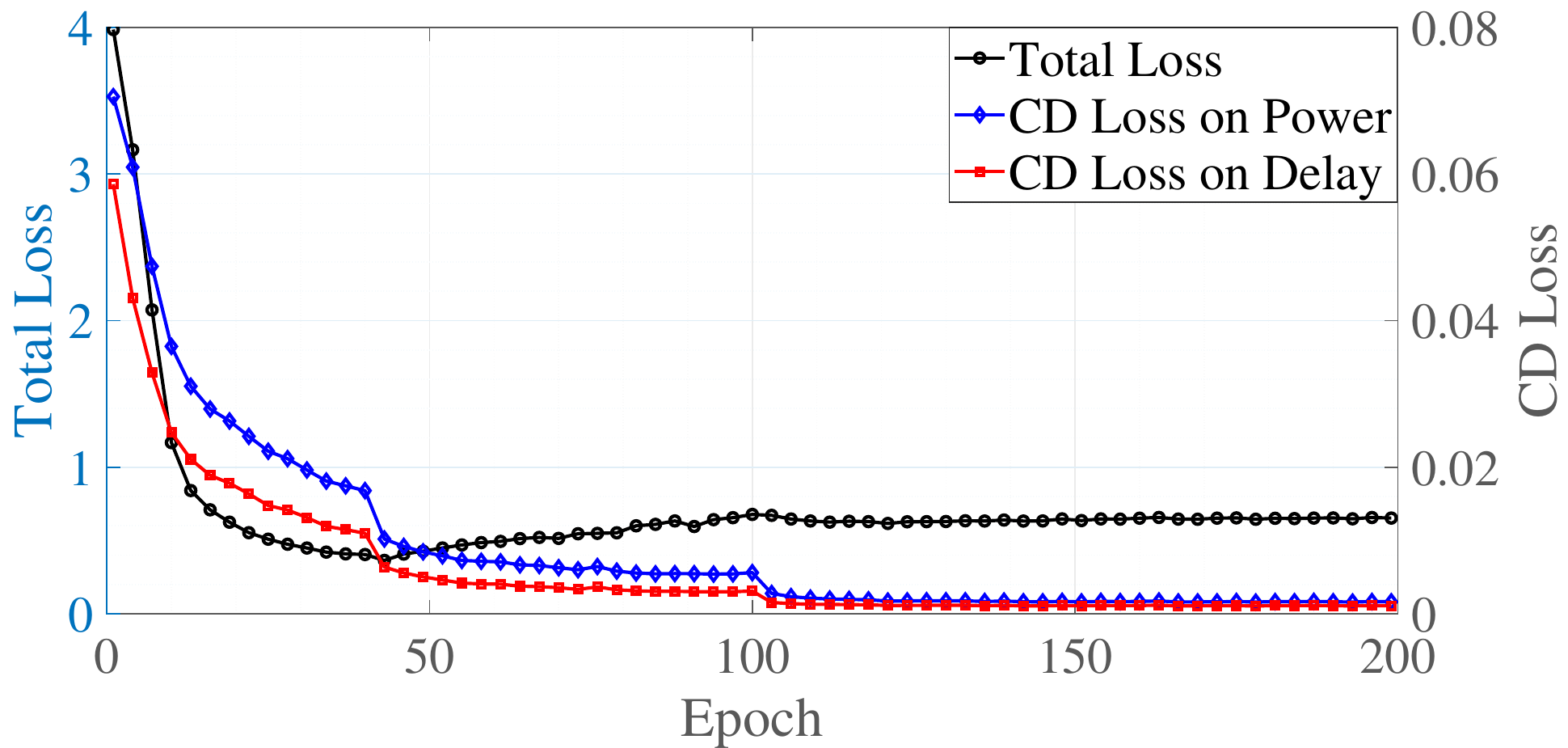}
}
\caption{The loss value versus the number of epochs on the test set.}
\label{total_loss_curve}
\end{figure*}

In the first set of simulations, we evaluate the convergence of the proposed ChannelFM-GT method and show its predictive performance. Fig.~\ref{total_loss_curve} depicts the total loss and the CD loss of the virtual power and delay point sets on the test set, where the first 100 epochs correspond to the pre-training stage and the remaining 100 epochs correspond to the fine-tuning stage. As shown in Fig.~\ref{total_loss_curve}(a), the Tx-side total loss decreases rapidly during the early training epochs and then gradually reaches a stable value. Meanwhile, the CD losses for both the virtual power and delay point sets decrease continuously and eventually converge. A similar convergence trend can be observed at the Rx side in Fig.~\ref{total_loss_curve}(b). Although the absolute total loss values on the two sides differ due to their distinct angle-grid dimensions and weight settings, both networks exhibit fast and stable convergence. In particular, the CD loss-based fine-tuning further reduces the geometric discrepancy between the predicted and target virtual point sets without destabilizing the learned mapping from the DT environment to the channel parameters.

\begin{figure*}[t]
    \centering
    \subfloat[\footnotesize Tx-side 3D PAS]{\includegraphics[width=0.37\textwidth]{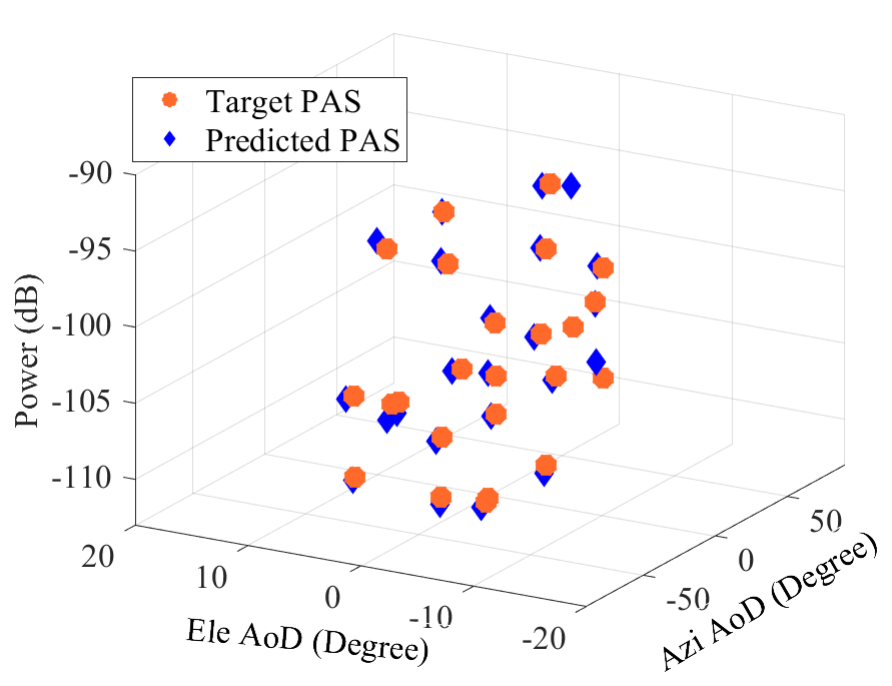}}
    \hfil
    \subfloat[\footnotesize Tx-side 3D DAS]{\includegraphics[width=0.37\textwidth]{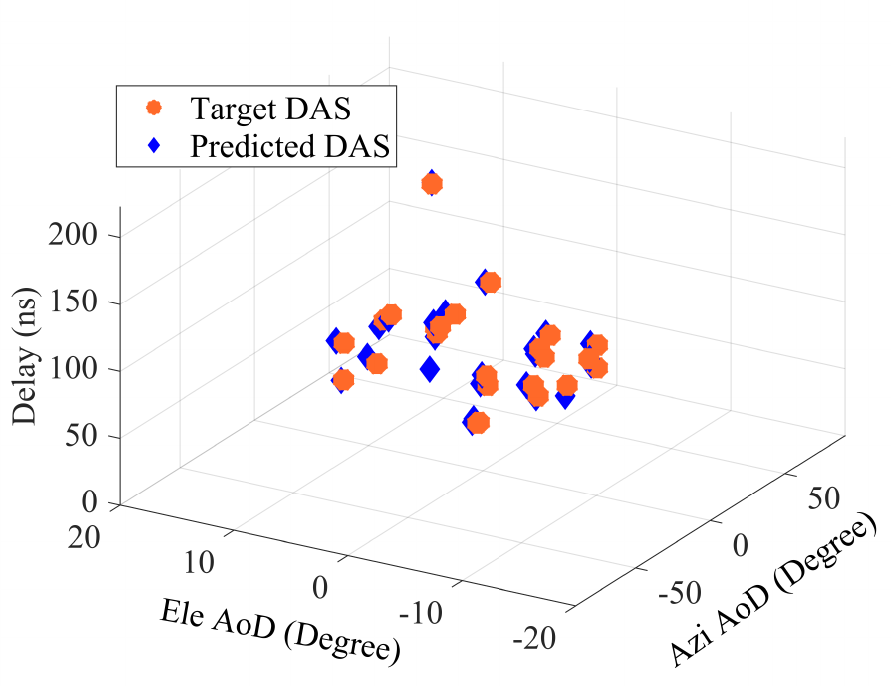}}
    \hfil
    \subfloat[\footnotesize Rx-side 3D PAS]{\includegraphics[width=0.37\textwidth]{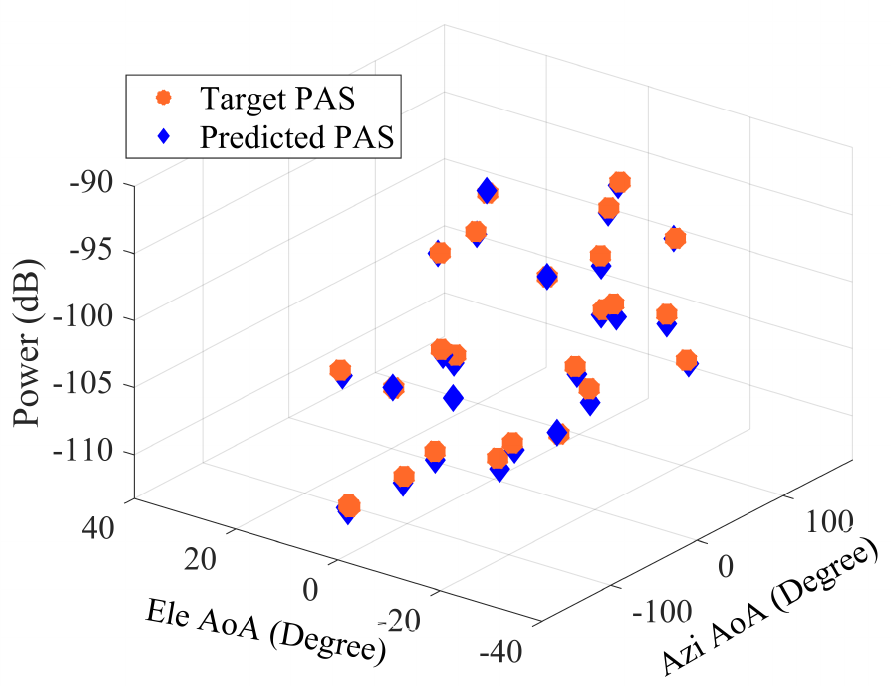}}
    \hfil
    \subfloat[\footnotesize Rx-side 3D DAS]{\includegraphics[width=0.37\textwidth]{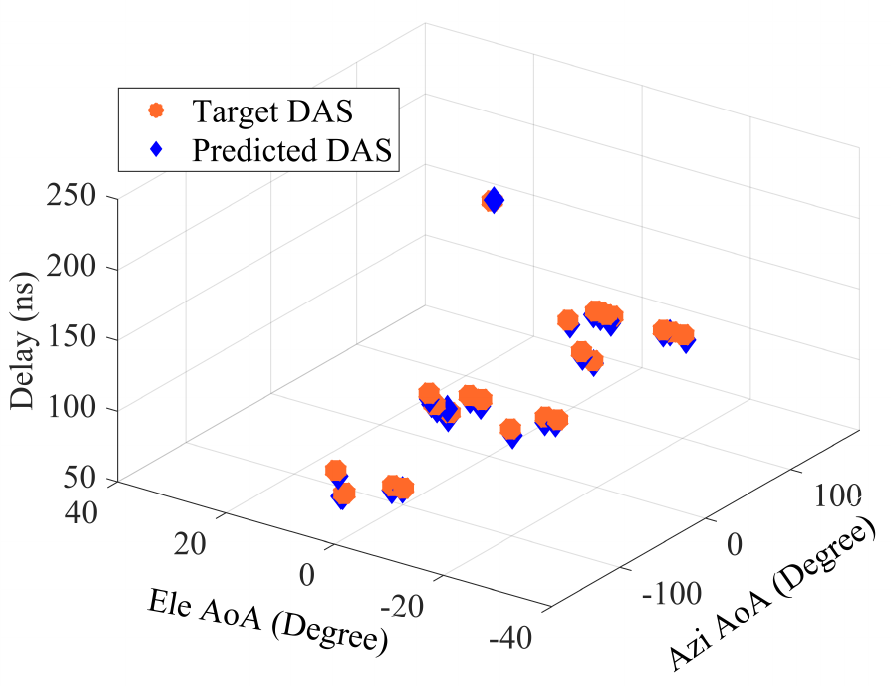}}
    \caption{The comparison results between the predicted and target values for a channel sample in the test set are displayed.}
    \label{predicted_channel_results}
\end{figure*}

Fig.~\ref{predicted_channel_results} further presents the predicted and target 3D PAS and DAS for a randomly selected channel in the test set. At both the Tx and Rx sides, most predicted parameters closely overlap with their corresponding target parameters in the azimuth-elevation angle domain. Moreover, the power and delay values of the dominant propagation paths are accurately recovered, while only small deviations occur for a few relatively weak paths. The consistency between the predicted and target PAS/DAS distributions demonstrates that ChannelFM-GT can effectively learn the relationship between the DT environment and the dual-side multipath characteristics. Overall, the results in Fig.~\ref{total_loss_curve} and Fig.~\ref{predicted_channel_results} show the stable convergence of the proposed learning strategy and its capability to generate physically consistent multipath distributions.

\subsection{Multipath Parameter Prediction Performance}
In the second set of simulations, we statistically analyze the multipath parameter prediction performance of the proposed ChannelFM-GT method at both the Tx and Rx sides. Since the predicted and ground-truth multipath sets may contain different numbers of unordered paths, a simple angle-based one-to-one association rule is adopted solely for performance evaluation. Specifically, for the $i$-th predicted path and the $j$-th ground-truth path in the $n$-th channel sample, the azimuth angle error is defined as
\begin{equation}
\Delta\phi^{{az}}_{n,i,j} =\min\left\{\left| \hat{\phi}^{{az}}_{n,i} - \phi^{{az}}_{n,j} \right|, 2\pi- \left| \hat{\phi}^{{az}}_{n,i}- \phi^{{az}}_{n,j}\right|\right\}.
\nonumber
\label{eq:eval_az_error}
\end{equation}
If the azimuth angle range is only $[-\pi/2, \pi/2]$, the error is simplified to $\Delta\phi^{{az}}_{n,i,j} =| \hat{\phi}^{{az}}_{n,i} - \phi^{{az}}_{n,j} |$. The elevation angle error is calculated as $\Delta\phi^{{el}}_{n,i,j} = | \hat{\phi}^{{el}}_{n,i}- \phi^{{el}}_{n,j} |$. A predicted path and a ground-truth path are regarded as a candidate pair when $ \Delta\phi^{{az}}_{n,i,j}\leq 1^\circ$ and $\Delta\phi^{{el}}_{n,i,j}\leq 1^\circ$. All candidate pairs are arranged in ascending order of $\Delta\phi^{{az}}_{n,i,j} +\Delta\phi^{{el}}_{n,i,j}$ and greedily selected while enforcing a one-to-one correspondence. 

Let $\mathcal{M}_{n}=\{(i,j)\}$ denote the resulting matched-path set for the $n$-th channel sample, where $i$ is the predicted path index and $j$ is the ground-truth path index. The total numbers of true positives, false positives, and false negatives are respectively given by $N_{\mathrm{TP}}= \sum_{n=1}^{N_{{test}}} \left|\mathcal{M}_{n}\right|$, $N_{\mathrm{FP}}=\sum_{n=1}^{N_{\mathrm{test}}}(\hat{L}_{n} - \left|\mathcal{M}_{n}\right| )$, and $N_{\mathrm{FN}}=\sum_{n=1}^{N_{\mathrm{test}}}(L_{n}-|\mathcal{M}_{n}|)$, where $L_{n}$ and $\hat{L}_{n}$ are the ground-truth and predicted numbers of paths, respectively. Denote $N_{{test}}$ as the number of channel samples in the test set. Accordingly, the precision, recall, and $\text{F}1$ score are calculated as $\mathrm{Precision}= N_{\mathrm{TP}} /(N_{\mathrm{TP}}+N_{\mathrm{FP}})$, $\mathrm{Recall}= N_{\mathrm{TP}}/(N_{\mathrm{TP}}+N_{\mathrm{FN}})$, and $\mathrm{F1}=2\times\mathrm{Precision}\times\mathrm{Recall}/(\mathrm{Precision}+\mathrm{Recall})$, respectively.

To evaluate the accuracy of the predicted path number, the path count MAE is defined as $\mathrm{MAE}_{L} = \frac{1}{N_{\mathrm{test}}} \sum_{n=1}^{N_{\mathrm{test}}} | \hat{L}_{n}-L_{n} |$. Since weak paths have a limited contribution to the reconstructed complete channel, we further introduce the ground-truth power coverage to quantify the proportion of channel power contained in the correctly detected paths:
\begin{equation}
P_{{cover}} = \frac{ \sum_{n=1}^{N_{\mathrm{test}}}\sum_{(i,j)\in\mathcal{M}_{n}} \alpha_{n,j}
}{ \sum_{n=1}^{N_{\mathrm{test}}} \sum_{j=1}^{L_{n}} \alpha_{n,j} },
\nonumber
\label{eq:power_coverage}
\end{equation}
where $\alpha_{n,j}$ is the ground-truth linear power of the $j$-th path in the $n$-th channel sample. 

For the matched paths, the prediction errors for the channel parameters are weighted by their ground-truth linear powers. The normalized weight of the $j$-th matched path in the $n$-th channel sample is $\omega_{n,j} =  \alpha_{n,j} / (\sum_{(i,r)\in\mathcal{M}_{n}} \alpha_{n,r} )$. The weighted MAEs (WMAE) of power and delay are then respectively expressed as
\begin{equation}
\begin{aligned}
\mathrm{WMAE}_{P} = &\frac{1}{N_{\mathrm{test}}} \sum_{n=1}^{N_{\mathrm{test}}} \sum_{(i,j)\in\mathcal{M}_{n}}\\
&\omega_{n,j} \left| 10\log_{10}\hat{\alpha}_{n,i} - 10\log_{10}\alpha_{n,j} \right|, 
\nonumber
\end{aligned}
\end{equation}
\begin{equation}
\begin{aligned}
\mathrm{WMAE}_{\tau} = \frac{10^{9}}{N_{\mathrm{test}}} \sum_{n=1}^{N_{\mathrm{test}}} \sum_{(i,j)\in\mathcal{M}_{n}}
\omega_{n,j} \left| \hat{\tau}_{n,i} - \tau_{n,j} \right|,
\nonumber
\end{aligned}
\end{equation}
where the power and delay errors are measured in \text{dB} and nanosecond (\text{ns}), respectively. In this way, the dominant paths in each sample contribute more to the resulting parameter prediction errors. These WMAEs characterize parameter accuracy conditional on successful angle association and do not directly penalize missed paths or unmatched predictions.

\begin{table}[t]
\centering
\caption{Multipath Parameter Prediction Performance on the Test Set.}
\label{tab:multipath_prediction}
\renewcommand{\arraystretch}{1.08}
\setlength{\tabcolsep}{7pt}
\begin{tabular}{lcc}
\toprule
\textbf{Metric} & \textbf{Tx Side} & \textbf{Rx Side} \\
\midrule
Precision (\%)          & 92.10 & 98.42 \\
Recall (\%)             & 93.03 & 98.44 \\
F1 Score (\%)           & 92.56 & 98.43 \\
Path Count MAE          & 0.396 & 0.265 \\
Power Coverage (\%)     & 92.35 & 99.41 \\
Power WMAE (dB)         & 1.71  & 0.80  \\
Delay WMAE (ns)         & 3.61  & 2.70  \\
\bottomrule
\end{tabular}
\end{table}

Table~\ref{tab:multipath_prediction} summarizes the multipath prediction results on the test set. At the Tx side, ChannelFM-GT achieves a precision of $92.10\%$, a recall of $93.03\%$, and an $\text{F}1$ score of $92.56\%$ under the strict $1^\circ$ angle constraint. Meanwhile, the path count MAE is only 0.396, indicating that the predicted number of multipath components closely agrees with the ground truth. More importantly, the correctly predicted Tx-side paths account for $92.35\%$ of the total ground-truth channel power. This result demonstrates that the predicted multipath set preserves most of the effective propagation energy, even when several weak paths are not accurately detected. The Rx-side model achieves higher prediction accuracy, with precision, recall, and $\text{F}1$ values of $98.42\%$, $98.44\%$, and $98.43\%$, respectively. Its path count MAE is reduced to 0.265, while the detected paths cover $99.41\%$ of the ground-truth channel power. Therefore, the proposed method successfully recovers almost all effective Rx-side multipath components.

Among the angle-matched path pairs, the power MAEs weighted by ground-truth power for the Tx- and Rx-side predictions are 1.71 dB and 0.80 dB, respectively. The corresponding delay WMAEs are 3.61 ns and 2.70 ns. Moreover, among the correctly detected paths, the power-weighted joint angle errors are $0.71^\circ$ and $0.38^\circ$ at the Tx and Rx sides, respectively. These results demonstrate that ChannelFM-GT can accurately recover not only the angle direction of the multipath channel but also the power and delay parameters of the dominant propagation paths. The predicted Tx- and Rx-side path parameter sets provide reliable inputs for the subsequent path alignment and channel reconstruction.

To further examine the sensitivity of the Tx-side results to the angle association constraint, the azimuth tolerance is relaxed from $1^\circ$ to $2^\circ$, while the elevation tolerance remains fixed at $1^\circ$. Under this constraint, the precision, recall, and $\text{F}1$ score increase to $94.82\%$, $95.78\%$, and $95.30\%$, respectively. Meanwhile, the power coverage increases from $92.35\%$ to $96.89\%$. These results suggest that a considerable proportion of the Tx-side paths unmatched under the strict $1^\circ$ criterion are near-miss predictions with relatively small azimuth deviations, rather than completely spurious or missed propagation paths.

\subsection{Channel Reconstruction Performance}
\begin{figure}[t]
\centering
\includegraphics[width=0.32\textwidth]{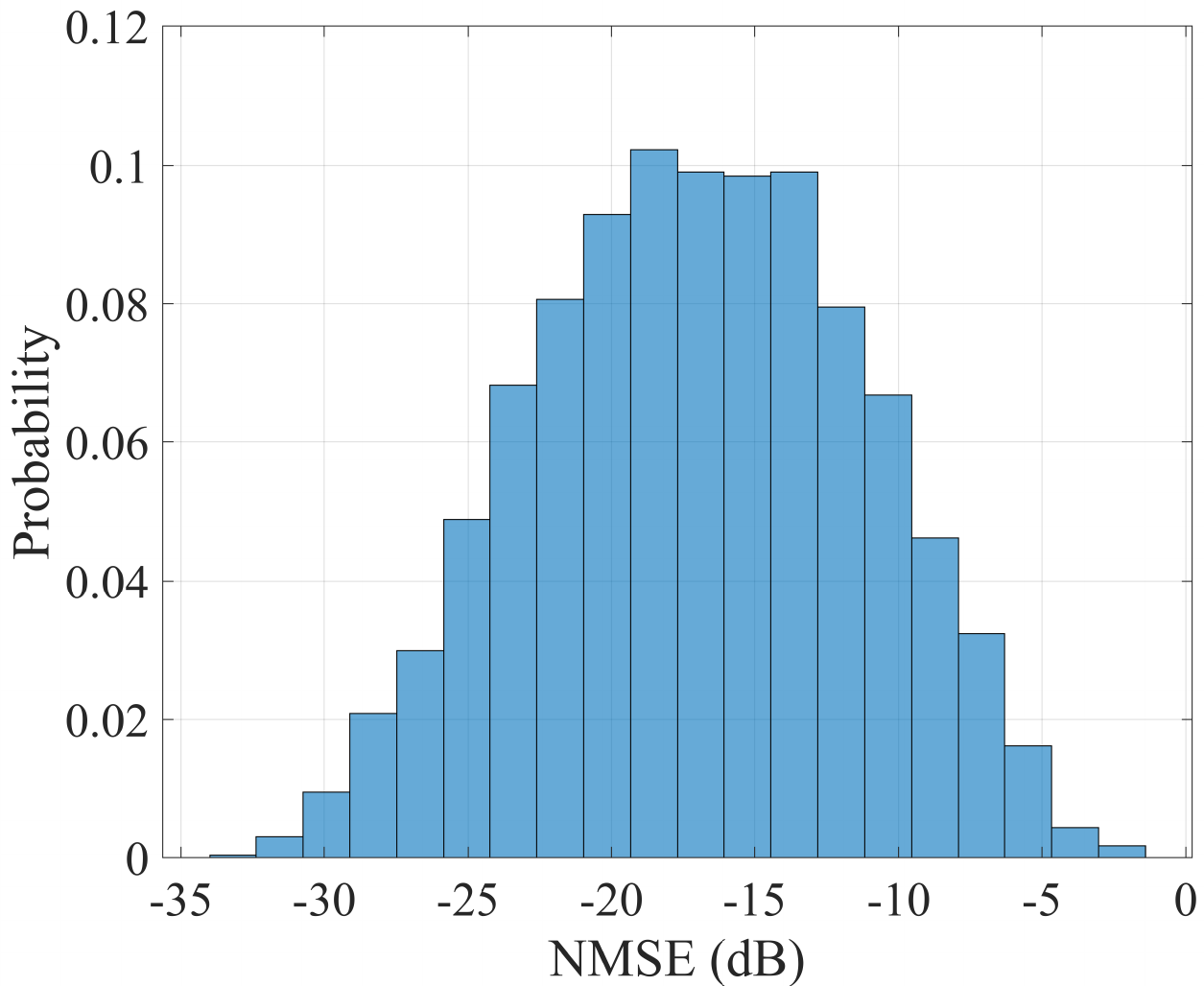}
\caption{The NMSE distribution on the test set.}
\label{fig_H_test}
\end{figure}
In the third set of simulations, we evaluate the performance of complete channel reconstruction after aligning the independently predicted Tx- and Rx-side multipath parameters using the proposed robust Hungarian matching method. Fig.~\ref{fig_H_test} shows the probability distribution of the normalized mean square error (NMSE) between the reconstructed and ground-truth channel matrices on the test set. The NMSE values are mainly concentrated in the low-error region, and the average NMSE reaches -13.6 dB. The average NMSE is defined as $\mathrm{NMSE}_a = 10\log_{10}(\frac{1}{N_{\mathrm{test}}} \sum_{n=1}^{N_{\mathrm{test}}} \frac{\left\|\mathbf H_n - \hat{\mathbf H}_n\right\|_F^2} {\left\|\mathbf H_n\right\|_F^2})$, where $\mathbf H_n$ and $\hat{\mathbf H}_n$ denote the ground-truth and reconstructed wideband channel matrices of the $n$-th test sample, respectively. Moreover, the average cosine similarity between the reconstructed and ground-truth channel matrices is $0.9774$. The  average cosine similarity is formalized as $\mathrm{CS}_a = \frac{1}{N_{\mathrm{test}}} \sum_{n=1}^{N_{\mathrm{test}}} \frac{ \left| \operatorname{vec}(\mathbf H_n)^H \operatorname{vec}(\hat{\mathbf H}_n) \right| }{ \left\|\mathbf H_n\right\|_F \|\hat{\mathbf H}_n\|_F}$, where $\operatorname{vec}(\cdot)$ stacks all elements of a channel matrix into a column vector. Therefore, the proposed path alignment method can effectively establish correspondence between Tx- and Rx-side multipath parameters, thereby preserving the dominant spatial and frequency-domain structures of the channel during reconstruction.

\subsection{Generalization Analysis}
\begin{figure}[t]
\centering
\includegraphics[width=0.32\textwidth]{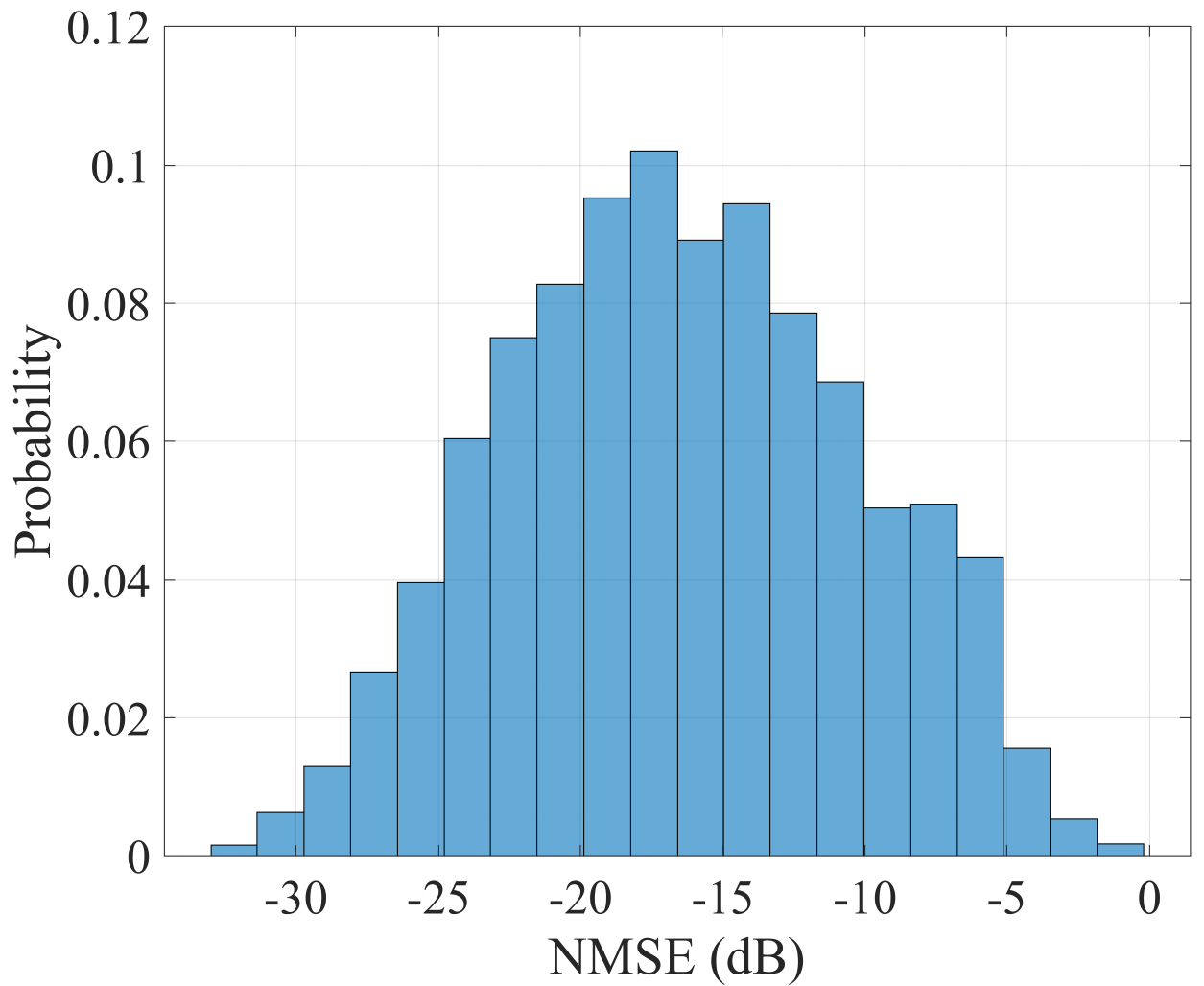}
\caption{The NMSE distribution on the reserved dataset.}
\label{fig_H_gen}
\end{figure}

In the fourth set of simulations, we evaluate the generalization performance of the proposed ChannelFM-GT on the reserved dataset, which contains previously unseen indoor scenes with geometric and material configurations similar to those used for training and test. We do not fine-tune the model on the reserved datasets and use the same evaluation methods and criteria as for the test set. As summarized in Table~\ref{tab:unseen_multipath}, the Tx- and Rx-side $\text{F}1$ scores remain at $90.71\%$ and $95.74\%$, respectively, while the corresponding power coverages reach $90.46\%$ and $97.98\%$. Although these results are moderately lower than those obtained on the test set, most effective propagation paths can still be correctly identified in previously unseen scenes. Moreover, the power WMAEs are limited to $1.85$ dB and $1.05$ dB, while the delay WMAEs are $3.94$ ns and $2.82$ ns at the Tx and Rx sides, respectively. These results show that ChannelFM-GT learns transferable mapping relationships between the DT environment and multipath propagation characteristics, rather than merely memorizing the training scenes.

Fig.~\ref{fig_H_gen} further shows the probability distribution of the NMSE on the reserved dataset. Compared with the test set, the results on the reserved dataset exhibit only a moderate performance degradation, while the overall NMSE distribution remains concentrated in the low-error region. The average NMSE and cosine similarity on the reserved dataset are -12.5 dB and 0.9702, respectively. These results demonstrate that ChannelFM-GT can generalize to previously unseen indoor scenes within the considered geometric and material configurations while preserving the channel's dominant spatial-frequency structure after reconstruction.

\begin{table}[t]
\centering
\caption{Multipath Prediction Performance in the Reserved Dataset.}
\label{tab:unseen_multipath}
\renewcommand{\arraystretch}{1.08}
\setlength{\tabcolsep}{7pt}
\begin{tabular}{lcc}
\toprule
\textbf{Metric} & \textbf{Tx Side} & \textbf{Rx Side} \\
\midrule
F1 Score (\%)   & 90.71 & 95.74 \\
Path Count MAE       & 0.590 & 0.536 \\
Power Coverage (\%)  & 90.46 & 97.98 \\
Power WMAE (dB)      & 1.85  & 1.05  \\
Delay WMAE (ns)      & 3.94  & 2.82  \\
\bottomrule
\end{tabular}
\end{table}

\subsection{Inference Latency and Near-RT Deployment Feasibility}
Finally, we evaluate the online inference latency of ChannelFM-GT on an NVIDIA RTX Pro 6000 GPU. The generative Transformer at the Tx-side and Rx-side requires 5.61 ms and 5.90 ms, respectively, to infer a channel sample from the DT environment. Since the two sides independently process the shared DT environment and have no mutual computational dependency, they can be executed in parallel. Therefore, the inference latency of dual-side multipath prediction is 5.90 ms per sample. The predicted Tx-side and Rx-side multipath distributions can be directly exposed to downstream xApps that require side-specific PAS or DAS information. 

For applications requiring a complete Tx-Rx path representation and a wideband MIMO channel, the optional path-alignment and channel reconstruction module is further invoked. This module requires only 0.24 ms per sample, resulting in a complete computational latency of approximately 6.14 ms under parallel dual-branch execution. These millisecond-level latencies indicate the potential of ChannelFM-GT for Near-RT RIC deployment, while allowing the proposed channel-knowledge service to flexibly expose either side-specific multipath distributions or fully reconstructed wideband channels according to the requirements of downstream xApps.

\section{Conclusion}
In this paper, we proposed ChannelFM-GT, a DT-enabled channel foundation model with generative Transformers that establishes an end-to-end learning capability from DT environments to structured wireless channels. Results show that ChannelFM-GT achieves Tx- and Rx-side multipath detection F1 scores of 92.56\% and 98.43\%, respectively, under a strict $1^\circ$ angle matching constraint. The reconstructed wideband channel matrix attains an average NMSE of -13.6 dB and a cosine similarity of 0.9774. The proposed method also exhibits satisfactory generalization to previously unseen indoor scenes with similar geometric and material configurations. These results show the strong potential of DT environments for training a channel foundation model. Moreover, the parallel dual-side multipath prediction and the optional path-alignment/channel-reconstruction module achieve latencies of 5.90 and 0.24 ms per sample, respectively, resulting in a computational latency of 6.14 ms. This millisecond-level latency supports the potential deployment of ChannelFM-GT as a Near-RT RIC inference xApp that exposes reusable, environment-aware structured channel knowledge to downstream xApps. Future work will progressively extend ChannelFM-GT to broader propagation scenarios and frequency bands.

\bibliographystyle{IEEEtran}
\bibliography{IEEEabrv,ref}
\vspace{-33pt}

\vfill
\end{document}